\documentclass[%
    reprint, onecolumn, aps, pra, 11pt,
    superscriptaddress, nobibnotes,
    amsfont,
    amsmath,
    amssymb,
]{revtex4-2}

\usepackage{caption}
\usepackage{graphicx}
\usepackage{physics}
\usepackage{mathtools}
\usepackage{booktabs}
\usepackage{hyperref}
\usepackage{placeins}
\usepackage{xcolor}
\usepackage[justification=raggedright, singlelinecheck=false]{caption}

\begin{document}

\title{Running the Quantum Bus: Color Code to Surface Code State Teleportation on a Superconducting
Quantum Processor}

\author{Hans Hohenfeld}
\email{hans.hohenfeld@uni-bremen.de}
\affiliation{%
    University of Bremen, Faculty 3 - Mathematics and Computer Science, 28359 Bremen, Germany
}
\author{Moritz Schmidt}

\affiliation{%
    University of Bremen, Faculty 3 - Mathematics and Computer Science, 28359 Bremen, Germany
}
\author{Elie Mounzer}

\affiliation{%
    German Research Center for Artificial Intelligence, 28359 Bremen,
    Germany
}
\author{Linnea Grans-Samuelsson}
\affiliation{D\'{e}partement de physique, Universit\'{e} de Sherbrooke, Sherbrooke, QC J1K 2R1, Canada}
\affiliation{Institut quantique, Universit\'{e} de Sherbrooke, Sherbrooke, QC J1K 2R1, Canada}

\begin{abstract}
    Mixed-code setups, such as using separate codes for storage and compute, provide a larger design
    space than single-code setups. We demonstrate logical state teleportation at distance 3 between
    a color code and a surface code on IQM's 54-qubit square-lattice superconducting QPU Emerald.
    To account for resets performed via readout and classically controlled correction, as well as
    higher readout noise rates and slower speeds than other circuit components, we augment the merge
    measurements with distance $d=2$ repetition codes. We implement a neural network decoder that
    outputs soft information and show that post-selecting on decoder uncertainty improves logical
    error rates from 0.3459(33) (no post-selection) to 0.0494(48) with a 10\% survival rate.  We
    compare to Tesseract and a sliding-window lookup table decoder. Furthermore, we show how to
    adapt color-to-surface code lattice surgery to larger distances and to yoking of the surface
    code, accounting for the different boundary orientations between rotated surface code with
    canonical syndrome extraction and triangular color code with superdense syndrome extraction on a
    square lattice. We benchmark the full circuits in simulation, and also perform stability
    simulations of the merge steps. Finally, we explore using a simple effective logical error model
    to estimate the logical error rates of larger circuits. Effective models enable fast cost
    estimation for optimization and compilation, including for decisions on when to switch between
    codes.
\end{abstract}

\maketitle

\section{Introduction}
\label{sec:intro}

Topological stabilizer codes, particularly the surface code~\cite{dennis2002a, horsman2012a} and
the color code~\cite{bombin2006}, are well suited to quantum computers with qubits arranged on
a 2D lattice with nearest-neighbor interactions, as is typical for superconducting quantum
processors. Over the past few years, below-threshold operation of both codes has been successfully
demonstrated in early quantum error correction experiments on superconducting quantum
hardware~\cite{kelly2015, krinner2022, zhao2022, acharya2023, ye2023, acharya2025, lacroix2025a,
rosenfeld2026, besedin2026}.

While both codes share the advantage of a 2D layout, they differ in trade-offs along other axes.
One difference is the number of qubits needed to implement either code under hardware
constraints. The canonical implementation of a distance $d$ surface code on a square-lattice qubit
grid, with one auxiliary qubit per stabilizer, requires $q_{sc}(d)=2d^{2}-1$ qubits. Implementing
the $(6,6,6)$ color code~\cite{bombin2006} on the same lattice, under the same assumption for
required auxiliaries~\cite{gidney2023}, requires $q_{cc}(d)=(3d^{2}-1)/2$ qubits. Since
$q_{cc}(d)/q_{sc}(d)\approx 0.75$ asymptotically, the color code has a notable advantage in qubit
footprint compared to the surface code.

Beyond its lower qubit count, the 2D color code offers computational advantages. It supports
transversal $H$ and $S$-gates~\cite{bombin2006}, which, in the surface code, would require
modifications such as folding, adding overhead in a 2D layout~\cite{moussa2016}. The transversal $H$
gate enables magic state cultivation~\cite{gidney2024, liao2026}, while consuming magic states to
implement $T$-gates via lattice surgery requires $S$-gate corrections~\cite{gidney2019}.  Notably,
even if cultivation is performed by starting out in a color code and escaping into a surface code,
as described in Ref.~\cite{gidney2024}, the $S$-gate corrections require a space-time volume of at
least $1.5d^{3}$ in a distance $d$ surface code~\cite{gidney2024a}.

Decodability presents another difference. The surface code can be efficiently decoded with
minimum-weight perfect matching~\cite {dennis2002a}, for which fast, high-quality implementations
are readily available~\cite{higgott2025}. As a consequence, it has a high threshold and good
near-threshold performance even under fast decoding~\cite{fowler2012}. Additionally, recent work has
shown that dense packing of the surface code, for instance using the yoked surface
code~\cite{gidney2025a}, can reduce qubit overhead for large storage areas on the QPU while
maintaining good decodability.

In comparison, the color code decoding problem is asymptotically hard~\cite{walters2026}. Under
near-optimal decoding~\cite{beni2025}, the color code can achieve performance comparable to the
surface code, even with a smaller qubit footprint, though with impractical computational runtime
(see Appendix~\ref{app:mem_scaling}), in particular for superconducting quantum processors with
syndrome extraction cycle times of about one microsecond~\cite{senior2026}. While notable efforts
have recently been made to achieve surface code decoding performance with the color code with
considerably less computational overhead~\cite{koutsioumpas2025a}, including real-time decoding with
neural networks~\cite{senior2026}, reaching decoding throughput practical for fast quantum computing
architectures at the distances and logical error rates required for large-scale fault-tolerant
algorithms remains an open problem.

The trade-offs between the color code and the surface code motivate considering a mixed-code
architecture, where the color code is used for computation and idle quantum information is stored in
surface code logical qubits, potentially densely packed to reduce overall qubit overhead. The idea
for such an architecture was introduced in Ref.~\cite{poulsennautrup2017}, together with a
fault-tolerant subsystem lattice surgery state teleportation protocol that enables the transfer of
quantum information between color code and planar rotated surface code logical qubits. A simpler
lattice surgery protocol for the same teleportation task, requiring no extra qubits at the seam, was
proposed in Ref.~\cite{shutty2022}.

Here, we experimentally demonstrate the logical state teleportation protocol introduced in
Ref.~\cite{shutty2022} on IQM's 54-qubit square-lattice superconducting QPU~\cite{abdurakhimov2024}.
We teleport logical Pauli basis states from a distance $d=3$ color code logical qubit to a distance
$d=3$ surface code logical qubit. We adapt the lattice surgery merge stabilizers to include a
spacelike repetition code, reducing the number of measurement repetitions in time and compensating
for noisier, slower readouts that require long idle periods on other qubits compared with
other operations. This adaption follows the strategy of using repetition codes for noisy readouts
proposed in~\cite{gunther2021}, and we show that it outperforms fully timelike repetition.  We also
train a neural network decoder and post-select on decoder confidence.

The work fits into a growing focus on demonstrating early fault tolerance. In addition to multiple
memory experiments~\cite{vigneau2025a, acharya2025, krinner2022, acharya2023, miao2023,
eickbusch2025, he2025, muniz2025, computing2026, caune2026, drouet2026, xin2026, zhang2026}, there
have been several demonstrations of logical operations~\cite{liu2026a, bluvstein2024,
reichardt2025, ryan-anderson2024, daguerre2025, lacroix2025, besedin2026a, harper2026}, and more
recently demonstrations of magic state preparation and injection~\cite{omanakuttan2026,
rosenfeld2026, liao2026, salesrodriguez2025, gupta2024, lin2026, mclauchlan2026, paetznick2026,
mcewen2022} and stability experiments~\cite{harper2026, eickbusch2026}. While finishing the present
manuscript, magic state cultivation with lattice surgery escape was demonstrated by the authors of
Ref.~\cite{liao2026}. The hardware results in Ref.~\cite{liao2026} partially overlap with ours, in
the sense that both demonstrate a version of lattice surgery between a color code and a surface
code. Our work differs at the level of circuit construction, where we introduce a spacelike
repetition code to reduce temporal overhead. We also implement a neural network decoder for the
mixed merge.  While we do not test our circuit for magic state cultivation with lattice surgery
escape, the construction would be straightforwardly applied to this setting.

Beyond the distance $d=3$ hardware demonstration, we design a mixed merge protocol for a
square-lattice layout that accounts for the different boundary orientations between the rotated
surface code and the superdense color code. We benchmark the protocol in simulation, both for color
code to surface code lattice surgery and color code to yoked surface code lattice surgery.  We also
explore how well a simple effective model captures the logical error rates for larger logical
circuits. Such a model can be used in fault-tolerant compilation and optimization, where direct
simulations may be too expensive to use at scale. As an example, we consider a setting with color
code compute, surface code transport, and yoked surface code storage, and use the effective model to
illustrate the logical error rate trade-offs when choosing whether to move a logical qubit to
storage for a period of idling.

\section{Hardware Experiments}
\label{sec:hardware}

\subsection{Main Results}
\label{sec:hardware_main}

\begin{figure}[h!]
    \centering
    \includegraphics{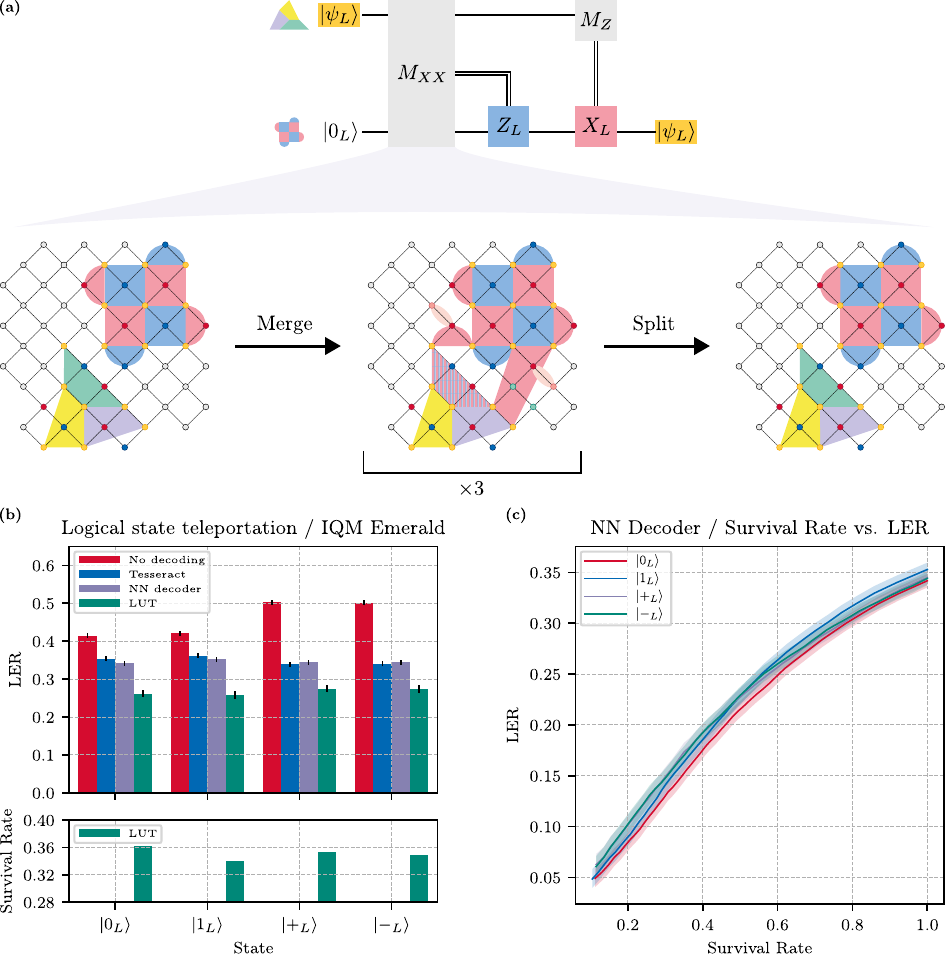}
    \caption{The joint logical $XX$ measurement in the color-to-surface code state teleportation
    circuit is implemented with three rounds of lattice surgery merge along the logical $X$
    operators of both code patches~\textbf{(a)}. To achieve full code distance in the
    absence of viable reset operations, the $X$-type merge auxiliary qubits are augmented with distance
    $d=2$ repetition codes. For decoding with \texttt{Tesseract} and the neural network decoder without
    post-selection, we achieve logical error rates of around 0.35 for all four Pauli-$X$ and $Z$
    basis states~\textbf{(b)}. The sliding lookup decoder (LUT) reaches around 0.25 logical error
    rate, albeit at the expense of only one third of the samples being accepted. The
    neural network decoder provides measure of uncertainty for its prediction, enabling a survival
    rate vs.\ decoding performance trade-off~\textbf{(c)}. For details, see main text.}
    \label{fig:c2s_main}
\end{figure}

We realize logical state teleportation from a distance $d=3$ color code logical qubit to a surface
code logical qubit of the same distance, using a lattice surgery procedure adapted
from~\cite{horsman2012a} to measure the joint logical $XX$ operator. The logical circuit, as
proposed in Refs.~\cite{poulsennautrup2017, shutty2022} and shown in Fig.~\ref{fig:c2s_main}a,
requires the target qubit to be initialized in the $\ket{0_{L}}$ state, before the joint measurement
is performed. After a subsequent measurement of the $Z$ operator on the source qubit, a classically
controlled logical bit-flip and phase-flip are applied on the target qubit, based on the measurement
outcomes.

Below the circuit in Fig.~\ref{fig:c2s_main}a we show the placement of the logical qubits on the 54
qubit square-lattice grid of IQM Emerald, as well as the main steps of the lattice surgery merge and
split operation to measure the $XX$ operator. The surface code is implemented with canonical
syndrome extraction, the color code with superdense syndrome extraction~\cite{gidney2023}.  The
state teleportation source is the color code logical qubit placed at the bottom center of the
grid, and the target is the surface code logical qubit in the top right. A merge can be performed
after initializing the two individual logical qubits and after one or more rounds of syndrome
extraction. We introduce two $X$ merge stabilizers at the seam of the logical qubits, such that
their parity is the outcome of the joint $XX$ measurement. (The two merge $X$ stabilizer
measurements anti-commute with the two $Z$ stabilizers at the seam, but commute with their product,
which remains in the instantaneous stabilizer group.) After at least three rounds of measuring the
stabilizers of the merged codes, the logical qubits can be split again by resuming separate
stabilizer measurement for each code, completing the $XX$ measurement.

All syndrome extraction circuits are
implemented without any reset operation, since the reset operation on Emerald is implemented by a
measurement in the computational basis with a subsequent classically controlled flip, which is slow
and may also introduce additional measurement errors~\cite{geher2025}. To achieve full circuit
distance, we augment the $X$ merge auxiliary qubits with a distance $d=2$ repetition code, shown in
Fig.~\ref{fig:c2s_main}a with light-red shaded areas. Alternatives to this construction are
discussed and compared in Section~\ref{sec:hardware_rep}.

We teleport the logical Pauli-$X$ and $Z$ basis states $\ket{0_{L}}$, $\ket{1_{L}}$, $\ket{+_{L}}$,
and $\ket{-_{L}}$ using a circuit setup with five total syndrome extraction rounds: one round with
separate logical qubits, three lattice surgery merge rounds, and finally one round corresponding to
splitting and measuring the logical qubits. For each basis the teleportation experiment is repeated
for $10^{5}$ samples. We instruct the backend to perform a heralding measurement after the initial
reset to discard shots that did not successfully initialize to $\ket{0}$ on all used physical qubits,
retaining 75\% of the shots. Furthermore, we apply the system's default dynamic decoupling settings
(Sec.~\ref{sec:hardware_backend}) to each circuit execution.

All shots are decoded offline. We compare the logical error rate after running the circuits and
post-processing the outcomes by (1)~performing no decoding on the syndrome data, (2)~decoding with
\texttt{Tesseract}~\cite{beni2025}, (3)~decoding with a neural network decoder, and (4)~decoding with a
sliding-window lookup table decoder~(LUT). For \texttt{Tesseract}, we use the default short-beam
configuration, as we found no improvement in decoding performance from increasing the beam size in
our experiments. The neural network decoder is structurally similar to \texttt{AlphaQubit}
1~\cite{bausch2024a} and 2~\cite{senior2026} with the implementation and training details outlined
in Appendix~\ref{app:nn_decoder}. The lookup table decoder operates by trying to find a matching
syndrome in a table populated by assuming at most a single weight-one fault per syndrome extraction
round, discarding shots with no matching syndrome. We discuss background and implementation
details for the lookup table decoder in Appendix~\ref{app:lut}. Both \texttt{Tesseract} and the
lookup table decoder operate with a calibrated noise model as a decoding prior, which is introduced in
Appendix~\ref{app:noise}. The comparison of the logical error rates under post-processing options
(1)--(4) is shown for each of the four teleported basis states in Fig.~\ref{fig:c2s_main}b.
\texttt{Tesseract} and the neural network decoder reach a logical error rate of about 0.35 for all
four basis states, providing a notable improvement compared to not correcting the teleported states.
With the lookup table decoder, we achieve logical error rates close to 0.25, though at the expense of
retaining only 32\% to 36\% of all shots. The exact logical error rates are summarized in
Table~\ref{tab:c2s_ler}.

\begin{table}[h]
    \caption{Logical error rates for logical state teleportation.}
    \label{tab:c2s_ler}
    \begin{tabular}{ccccc}
        \toprule
        \textbf{State} &
        \textbf{No decoding} &
        \textbf{Tesseract} &
        \textbf{NN decoder} &
        \textbf{LUT} \\
        \midrule
        $\boldsymbol{\ket{0_{L}}}$
            & 0.4150(69) & 0.3538(67) & 0.3418(66) & 0.2617(102) \\
        $\boldsymbol{\ket{1_{L}}}$
            & 0.4206(69) & 0.3622(67) & 0.3529(67) & 0.2592(105) \\
        $\boldsymbol{\ket{+_{L}}}$
            & 0.5023(70) & 0.3398(66) & 0.3449(66) & 0.2751(105) \\
        $\boldsymbol{\ket{-_{L}}}$
            & 0.5016(70) & 0.3401(66) & 0.3441(66) & 0.2729(105) \\
        \bottomrule
    \end{tabular}
\end{table}

The neural network decoder outputs a single floating point value $y\in[-\infty, \infty]$,
for which we take values $\geq 0$ as prediction that the logical observable flipped. We can relate
the values $y$ to probabilities for an observable flip by transforming them with the sigmoid function
$\sigma:\mathbb{R}\to[0, 1]$ given by
\begin{equation}
    \sigma(y) \coloneq \frac{1}{1+e^{-y}},
\end{equation}
providing a measure of uncertainty for the prediction made by the decoder~\cite{mi2026, carty2026,
dentelski2026}. We can then post-select, rejecting probabilities in a neighborhood of
$\sigma(y)=0.5$ to filter out shots with high uncertainty effectively. Scaling the size of that
neighborhood leads to different survival rates and logical error rates for each teleportation
experiment, as shown in Fig.~\ref{fig:c2s_main}c. We find that for the neural network decoder to
reach about the same logical error rate as the lookup table decoder, i.e.\ about 25\%, it can retain
60\% of the shots, compared to only about 35\% for the lookup table decoder.  With stronger
filtering, the neural network decoder reaches a logical error rate of 0.0494(48) across all four
teleported states at a 10\% survival rate.

\subsection{Measurement Repetition}
\label{sec:hardware_rep}

\begin{figure}[t]
    \centering
    \includegraphics{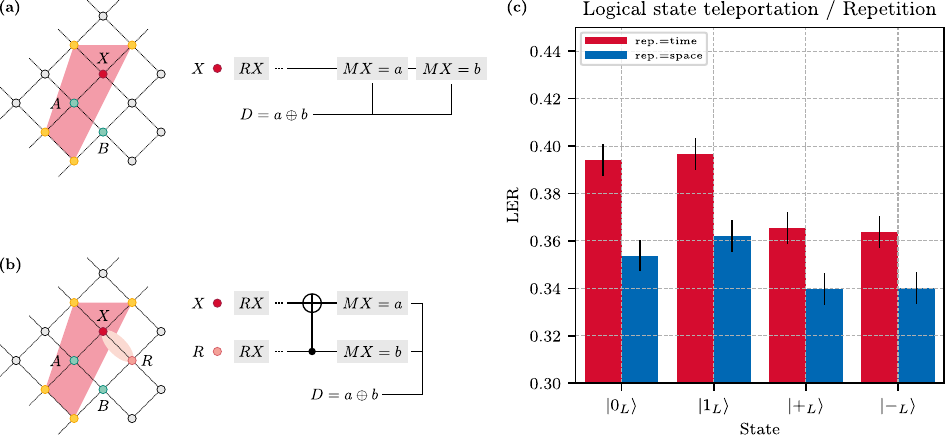}
    \caption{To achieve full circuit distance in the state teleportation circuit, we augment the $X$
    merge auxiliary qubits with a repetition code that can be realized either in time~\textbf{(a)}
    or space~\textbf{(b)}. Running either circuit variant shows considerably better performance for
    the repetition in space~\textbf{(c)}, as it avoids increasing circuit duration and idle times by
    repeating measurements in two of the three merge rounds. Circuit gate set simplified for
    clarity, for details see main text.}
    \label{fig:c2s_repmodes}
\end{figure}

A notable aspect of the color-to-surface code teleportation circuit is that it is constructed
without reset operations at the start of each syndrome extraction cycle. For memory circuits,
this is not a limitation or detrimental to performance~\cite{geher2025}, but lattice surgery
operations have additional requirements due to the timelike boundaries. To achieve full circuit
distance in the teleportation circuit, three options are: Increase the number of merge cycles from
three to five~\cite{geher2025}, repeat the measurements of $X$ merge stabilizers in the first two
rounds of the merge with an additional detector on the repeated measurement, or perform the
repetition in space with an additional auxiliary qubit and detector. The latter two variants are
shown in Fig.~\ref{fig:c2s_repmodes} with a circuit fragment for the four-body $X$ stabilizer in the
merge.  The equivalent construction has to be applied to the other $X$ merge stabilizer.

We ran the state teleportation for all four Pauli-$X$ and $Z$ basis states with both circuit
variants on Emerald, using the settings described in Sec.~\ref{sec:hardware_main}. Decoded with
\texttt{Tesseract} and its default short-beam configuration, we find that the variant with a
repetition code in space is overall beneficial, achieving notably lower logical error rates for all
four basis states. This finding is unsurprising: a measurement on Emerald takes about $1\mu s$.
Hence, repeating measurements in two cycles increases the overall circuit duration considerably and
causes longer idle times on qubits waiting for the measurements to conclude. Having established
this, we performed most hardware experiments with the circuit variant that repeats the measurements
in space.

\subsection{Quantum Memory}
\label{sec:hardware_mem}

\begin{figure}[t]
    \centering
    \includegraphics{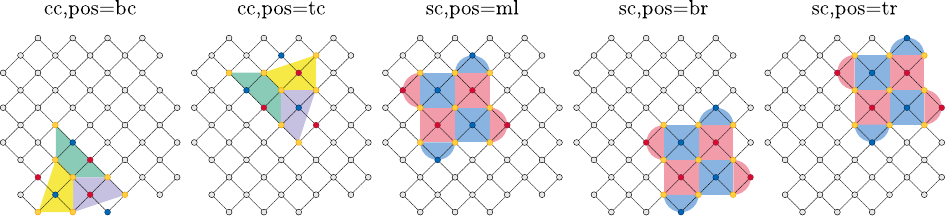}
    \caption{Placement of two distance $d=3$ color code (cc) and three distance $d=3$ surface code
    logical qubits on IQM Emerald's 54-qubit square-lattice grid. The surface code uses the
    canonical syndrome extraction circuit~\cite{dennis2002a}, whereas the color code is implemented
    with the superdense syndrome extraction circuit from Ref.~\cite{gidney2023}, both adapted to the
    IQM gate set and hardware capabilities. The position on the grid is encoded as follows: bc - bottom
    center, tc - top center, ml - middle left, br - bottom right, and tr - top right.}
    \label{fig:mem_placement}
\end{figure}

\begin{figure}[t]
    \centering
    \includegraphics{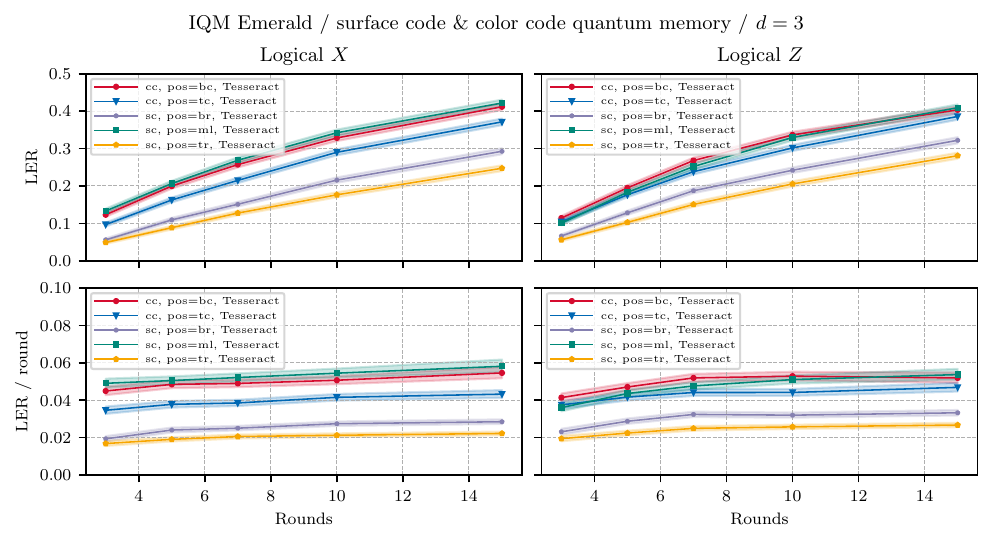}
    \caption{Logical error rate (top row) and logical error rate per round (bottom row) for
    the logical $X$ observable (left) and the logical $Z$ observable (right) for all quantum memory
    experiments executed on IQM Emerald. Experiments were conducted for all code placements shown in
    Fig.~\ref{fig:mem_placement}, with $r\in\{3,5,7,10,15\}$ syndrome extraction rounds. Circuits were
    run for 60.000 shots each, of which post-selection on successful initialization retained about 75\%.}
    \label{fig:mem_results_emerald}
\end{figure}

Before conducting any state teleportation experiments on IQM's Emerald 54-qubit superconducting QPU,
we assessed the performance of individual logical qubits with different placements on the device. To
this end, we performed quantum memory experiments with two different placements of a distance $d=3$
color code and three different surface code placements of the same distance.  All five
configurations are shown in Fig.~\ref{fig:mem_placement}. We evaluated each
configuration separately for logical $X$ and logical $Z$ observables and with
$r\in\{3,5,7,10,15\}$ rounds on the device, sampling 60,000 shots.
We decoded all shots offline using \texttt{Tesseract}~\cite{beni2025} to obtain the logical error
rate~(LER) $p_{l}$ for the experiment. We furthermore compute the logical error rate per round
$p_{r}$ as~\cite{beni2025}:
\begin{equation}
    p_{r} \coloneq \frac{1}{2}(1-(1-2p_{l}))^{\frac{1}{r}}.
\end{equation}
For the memory experiments we find logical error rates as shown in
Fig.~\ref{fig:mem_results_emerald} and listed in Table~\ref{tab:emerald_mem_ler}.

\begin{table}[h]
    \centering
    \caption{Quantum memory logical error rates.}
    \label{tab:emerald_mem_ler}
    \begin{tabular}{cccccccc}
        \toprule
        & & & \multicolumn{5}{c}{\textbf{Syndrome extraction rounds}} \\
        \cmidrule(lr{.2em}){4-8}
        \textbf{Code} & \textbf{Pos.} & \textbf{Logical} &
        \textbf{3} & \textbf{5} & \textbf{7} & \textbf{10} & \textbf{15} \\
        \cmidrule(lr{.2em}){1-1}
        \cmidrule(lr{.2em}){2-2}
        \cmidrule(lr{.2em}){3-3}
        \cmidrule(lr{.2em}){4-4}
        \cmidrule(lr{.2em}){5-5}
        \cmidrule(lr{.2em}){6-6}
        \cmidrule(lr{.2em}){7-7}
        \cmidrule(lr{.2em}){8-8}
        cc & bc & $X$ & 0.1231(57) & 0.1998(70) & 0.2571(77) & 0.3284(84) & 0.4118(89) \\
        cc & bc & $Z$ & 0.1142(55) & 0.1951(69) & 0.2680(78) & 0.3365(85) & 0.4035(89) \\
        cc & tc & $X$ & 0.0969(52) & 0.1625(65) & 0.2149(73) & 0.2900(82) & 0.3714(88) \\
        cc & tc & $Z$ & 0.1043(53) & 0.1765(67) & 0.2382(76) & 0.3017(82) & 0.3858(88) \\
        sc & br & $X$ & 0.0559(40) & 0.1093(54) & 0.1512(63) & 0.2158(73) & 0.2928(82) \\
        sc & br & $Z$ & 0.0663(43) & 0.1282(58) & 0.1873(68) & 0.2421(76) & 0.3221(84) \\
        sc & ml & $X$ & 0.1333(60) & 0.2065(72) & 0.2688(79) & 0.3423(85) & 0.4218(90) \\
        sc & ml & $Z$ & 0.1006(52) & 0.1832(68) & 0.2520(77) & 0.3297(84) & 0.4091(89) \\
        sc & tr & $X$ & 0.0489(38) & 0.0885(50) & 0.1276(59) & 0.1764(68) & 0.2474(78) \\
        sc & tr & $Z$ & 0.0561(40) & 0.1027(53) & 0.1507(63) & 0.2054(72) & 0.2809(82) \\
        \bottomrule
        \end{tabular}
\end{table}

\subsection{Circuits}
\label{sec:hardware_circuits}

\begin{figure}[t]
    \centering
    \includegraphics{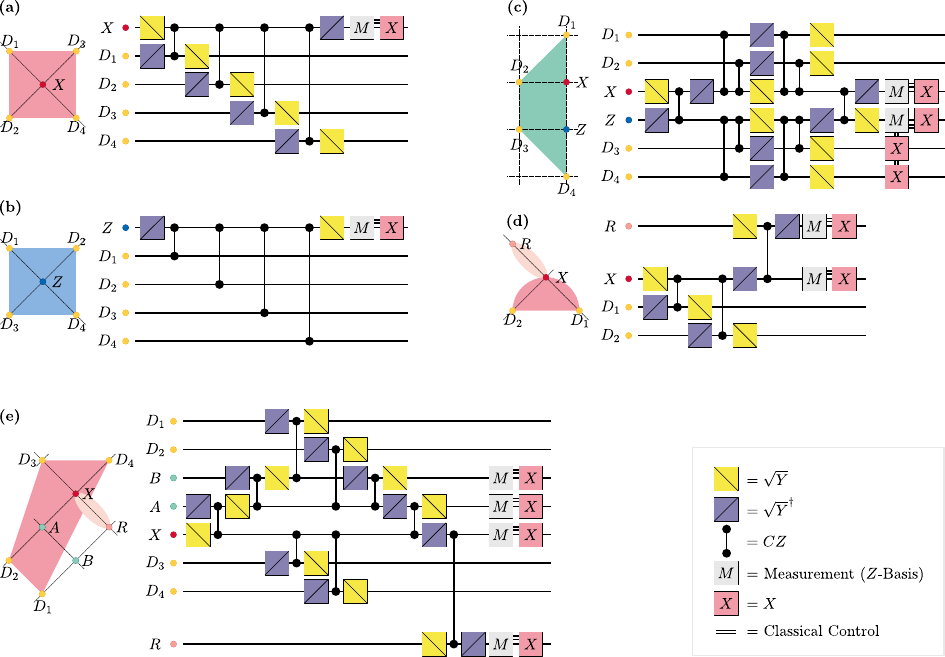}
    \caption{The surface code syndrome extraction circuits for $X$~\textbf{(a)} and $Z$~\textbf{(b)}
    stabilizers are the standard surface code circuits~\cite{dennis2002a} implemented in IQM's
    native gate set. For the color code stabilizers, we use the superdense syndrome extraction
    circuits~\textbf{(c)} with entangled auxiliary qubits, as introduced in~\cite{gidney2023}. The
    two-body $X$ merge stabilizer~\textbf{(d)} is implemented like a surface code stabilizer but
    with the auxiliary qubit augmented with a distance $d=2$ repetition code. The four-body $X$
    stabilizers in the merge is realized by creating a three qubit GHZ state and corresponding
    measurement. Here the relevant auxiliary qubit is also augmented with a repetition code. All circuits are
    implemented without explicit reset operations and use a classically controlled bit-flip after
    each measurement instead, which is inlined and its effect applied in post-processing. For
    details, see main text.}
    \label{fig:circuits_hw}
\end{figure}

The primary gates supported by IQM Emerald natively, from which all circuits are constructed, are
the controlled-$Z$ gate $CZ$ as two-qubit Clifford and the phased $X$ rotation gate $R_{\phi}$
defined by
\begin{equation}
    R_{\phi}(\theta) \coloneq e^{-i(X\cos\phi + Y\sin\phi)\theta/2}.
\end{equation}
From this gate, various single-qubit Clifford gates, such as the Paulis and quarter rotations
($\sqrt{X}$, $\sqrt{Y}$, \ldots) can be derived. To transition qubits between the $X$ and $Z$
basis, we use $\sqrt{Y}$ and $\sqrt{Y}^{\dagger}$ gates, since
\begin{align}
    \sqrt{Y}\ket{0}&\equiv \ket{+} & \quad & \sqrt{Y}^{\dagger}\ket{+}\equiv\ket{0} \\
    \sqrt{Y}\ket{1}&\equiv \ket{-} & \quad & \sqrt{Y}^{\dagger}\ket{-}\equiv\ket{1},
\end{align}
up to a global phase.

The system supports measurements and resets in the $Z$ basis. The latter is implemented as a
measurement followed by a classically controlled conditional $X$ gate. Since we measure auxiliaries
at the end of every syndrome extraction round, this construction is inefficient and introduces
additional readout errors~\cite{geher2025}. We therefore omit the reset operations from
the syndrome extraction circuits and instead add a classically controlled $X$ gate conditioned on
the previous syndrome measurement outcome. All syndrome extraction circuits for the stabilizers of
the individual logical qubits, as well as the merge stabilizers at the seam, are shown in
Fig.~\ref{fig:circuits_hw}. The surface code implementation follows the canonical circuits and
operation order introduced in Ref.~\cite{dennis2002a}. For the color code, we implemented the
superdense syndrome extraction circuit proposed in Ref.~\cite{gidney2023}. The circuit uses
entangled auxiliary qubits to extract the syndromes for the $X$ and $Z$ stabilizers simultaneously,
without requiring intermediate measurements or additional flag-qubits. This makes it a suitable
choice for a space constrained system and reduces overall circuit duration and noise from idle
qubits. Whether this circuit construction preserves the code distance for the color code is an open
question~\cite{gidney2023}; recent work~\cite{lacroix2025} shows that it achieves full circuit
distance up to $d=7$ via \texttt{MaxSAT}, and finds no counterexamples via heuristic search for
distances up to $d=15$.

The smaller of the two $X$ stabilizers in the merge is structurally identical to a two-body $X$
stabilizer in the surface code, but is augmented with a distance $d=2$ repetition code on the
auxiliary qubit, as outlined in Sec.~\ref{sec:hardware_rep}, adding a second auxiliary qubit. The
larger, four-body $X$ stabilizer in the merge requires a more involved setup, since three qubits
between the color code and surface code logical qubits must be included in the circuit to
enable both codes to interact. Here, we create a GHZ state $\ket{\psi}\equiv \frac{1}{\sqrt{2}}
(\ket{000}+\ket{111})$ on the three qubits between the codes and perform the $X$ stabilizer
extraction by interaction between the involved data qubits and their nearest-neighbor auxiliary
qubit on the grid. We provide a derivation of the circuit construction in Appendix~\ref{sec:app_zx}.
The four-body $X$ merge stabilizer is also augmented by a distance $d=2$ repetition code, adding
a fourth auxiliary qubit.

We implemented all circuits in \texttt{Stim}~\cite{gidney2021} and translated them to IQM pulse
programs using our own custom translation layer. Classically controlled operations in the
\texttt{Stim} circuits are inlined into the detectors and logical observables with the
\texttt{with\_inlined\_feedback()} method provided by \texttt{Stim}. Hence, no classically
controlled operations are performed online on the device. All simulation circuits discussed in later
sections of this work were implemented using the same gate set and principles (though without
translation to an IQM pulse program, as simulations were performed directly with \texttt{Stim}).

Following the approach in Ref.~\cite{lacroix2025}, we tested all circuits for fault
distance. For each circuit, we checked the code distance using \texttt{Stim}'s built-in heuristics.
Furthermore, for all hardware circuits we exported a \texttt{MaxSAT} program for the circuit
distance and solved for the distance to confirm circuit correctness, using the solver in
Ref.~\cite{pan2025}.

\subsection{Dynamic Decoupling}
\label{sec:hardware_backend}

We use IQM's standard dynamic decoupling settings: the backend circuit compiler is instructed to
fill idle windows widows during circuit execution with dynamic decoupling sequences. By default, it
chooses from three sequences:
\begin{itemize}
    \item A short, centered CPMG~\cite{carr1954, meiboom1958} sequence ($XX$) for windows of at
        least two single-qubit gate durations,
    \item a medium length, left-aligned XY4~\cite{maudsley1986} sequence ($YXYX$) for windows of
        at least 5, and
    \item a long, left-aligned EDD~\cite{viola2003} sequence ($XYXYYXYX$) for windows of at least 9.
\end{itemize}
Exact choice and placement of these sequences is left to the compiler. These defaults are not a
limitation, the compiler in principle accepts dynamic decoupling sequences built from single-qubit
rotations with configurable minimum duration and alignment.

\clearpage

\section{Scaling and Yoking Color-to-Surface Code Teleportation}
\label{sec:scaling}

In this Section we scale the color-to-surface code state teleportation protocol demonstrated on IQM
Emerald to large-scale settings and verify the larger distances in simulation. We first show how
the protocol can be realized for arbitrary distances on a square-grid layout, then show how a
color code compute qubit can interact with memory qubits stored as yoked surface
codes~\cite{gidney2025a}.

\subsection{Generalization to Larger Distances}
\label{sec:c2s_tele_scaling}

\begin{figure}[t]
    \includegraphics[width=\textwidth]{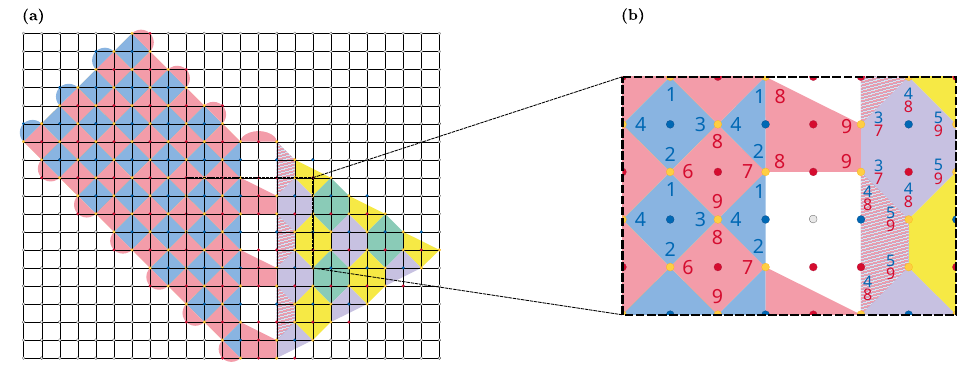}
    \caption{\textbf{(a)}~Layout of lattice surgery between a distance-7 color code (bottom right) and
        surface code (top left) on a system with square lattice connectivity.
        The surface code patch extends during the merge to create aligned patch boundaries.  The
        patches are spaced with one column of auxiliary qubits between the boundaries, which are
        used as measurement qubits and provide extra connectivity for merge stabilizers.
        \textbf{(b)}~Schedule of data interactions in the generalized color-to-surface code teleportation
        circuits. The numbers show the time steps of $CZ$ gates between auxiliary and data qubits.
        The time steps of $X$ and $Z$ stabilizer data interactions are indicated in blue and red
        The merge stabilizers are synchronized with the surface code patch schedule
        on the left and the color code schedule on the right. Surface code $X$ and $Z$ stabilizers
        follow two different diagonal schedules while all color code stabilizers follow the same
        schedule irrespective of their color.}
    \label{fig:scaling_overview}
\end{figure}

The traditional single-auxiliary circuit for the rotated surface code and the superdense circuit for
the color code both measure stabilizers on a square-grid architecture efficiently and
fault-tolerantly. However, logical patches of the same code distance have different orientations, as
well as different lengths of their patch boundaries, as shown in Fig.~\ref{fig:scaling_overview}.

When performing lattice surgery, for $d=3$, the gap between the boundaries can still be bridged with
just the merge stabilizers (Fig.~\ref{fig:c2s_main}). For larger distances, we instead
asymmetrically extend the surface code patch during surgery such that the boundaries align. The
extended surface code boundary then consists of weight-three $Z$-stabilizers. The auxiliary data
qubits in the extended region are both initialized and measured out in the Pauli-$Z$ basis.

The surgery uses two types of stabilizers. The joint logical $XX$ operator is measured using newly
introduced weight-four $X$-stabilizers between the codes, along with a single weight-two
$X$-stabilizer. To implement syndrome extraction circuits that can measure these merge stabilizers,
we leave space for one column of auxiliary qubits between the patches used as measurement qubits.

Adding the merge $X$-stabilizers to the instantaneous stabilizer group (ISG) fuses the weight-three
$Z$-stabilizers at the surface code boundary with their opposing weight-four $Z$-stabilizers at the
color code boundary, forming joint weight-seven $Z$-stabilizers. These higher-weight $Z$ stabilizers
do not need to be measured explicitly: similar to the logical $XX$-stabilizers, they can be
generated by correlating the lower-weight checks. Therefore, after measuring the merge
$X$-stabilizers, we reintroduce the individual lower weight $Z$ checks to the ISG, which fuses all
merge $X$-stabilizers back to the logical $XX$-stabilizer. By cycling between the ISGs of these two
gauge fixings we effectively measure the weight-$2d$ logical $XX$-stabilizer and the weight-seven
$Z$ merge stabilizers by combining the parities of the decomposed lower-weight checks.

\begin{figure}[t]
    \centering
    \includegraphics[width=\textwidth]{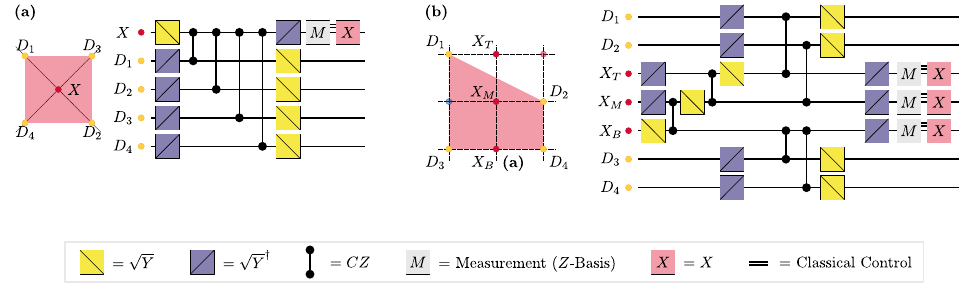}
    \caption{Syndrome extraction circuits for the generalized color-to-surface code teleportation in
        the IQM native gate set. All plaquettes that are not shown follow the extraction circuits
        from Fig.~\ref{fig:circuits_hw}. \textbf{(a)}~the surface code $X$-stabilizer extraction circuits
        are scheduled after the surface code $Z$-stabilizers in a diagonal pattern. This permits a
        simultaneous basis change on all surface code data qubits, synchronizing color code
        and surface code and saving extra time steps between $CZ$-gates. \textbf{(b)}~the four-body
        $X$-stabilizer in the lattice surgery merge is measured by creating a GHZ state on its three
        auxiliary qubits. In the generalized layout malign hook errors can be prevented via
        scheduling. Thus, the merge $X$-stabilizer can be measured by the joint parity of single
        qubit measurements on the auxiliary qubits.}
    \label{fig:scaling_circuits}
\end{figure}

Fig.~\ref{fig:scaling_circuits} shows the merge stabilizer circuits in the IQM Emerald native gate
set. The $X$-stabilizers (Fig.~\ref{fig:scaling_circuits}~\textbf{(c)}) in the merge region mimic
the surface code $X$-stabilizer circuits (Fig.~\ref{fig:scaling_circuits}~\textbf{(a)}), following a
diagonal schedule~\cite{kishony2026}. Each merge stabilizer requires three auxiliary qubits to reach
all data qubits; these measurement qubits are entangled at the beginning of each cycle and can then
be measured individually at the end of the circuit. Fig.~\ref{fig:scaling_overview} shows the data
interaction schedule of plaquettes during the merge, where the left side operates on the schedule of
the surface code patch and the right side operates on the schedule of the color code patch. The
weight-four merge $X$-stabilizers can follow the color code $X$-measurement schedule, because their
three auxiliary qubits enable parallel data interaction. In this schedule, hook errors can only
occur orthogonally to the logical $X$ operators. For the generalized layout, we also use
measurement repetition codes, as shown in Fig.~\ref{fig:c2s_repmodes}~\textbf{(a)}. Distributing the
repetition codes in space is not feasible since the surface code tiles in the extension region have
no auxiliary qubits available. The resulting merge circuits fit into the 14 time steps of the
six-body color code superdense extraction circuits (Fig.~\ref{fig:scaling_circuits}~\textbf{(b)}),
which define the memory cycle time. Therefore, lattice surgery does not slow down the logical clock
speed. During lattice surgery the surface code and color code stabilizer circuits have to be
synchronized. In the memory steps of the teleportation the surface code patch could run at a faster
logical clock speed than the color code patch. Still, it would require patches to resynchronize
before every lattice surgery. Following the reasoning for a longer but globally synchronized
diagonal schedule in~\cite{kishony2026}, we choose to keep the global schedule for memory, giving
permanent synchronization at the cost of a slight time overhead.

The derivation of the merge circuits via ZX-calculus is shown in Appendix~\ref{sec:app_zx}.

\begin{figure}[t]
    \centering
    \includegraphics[width=\textwidth]{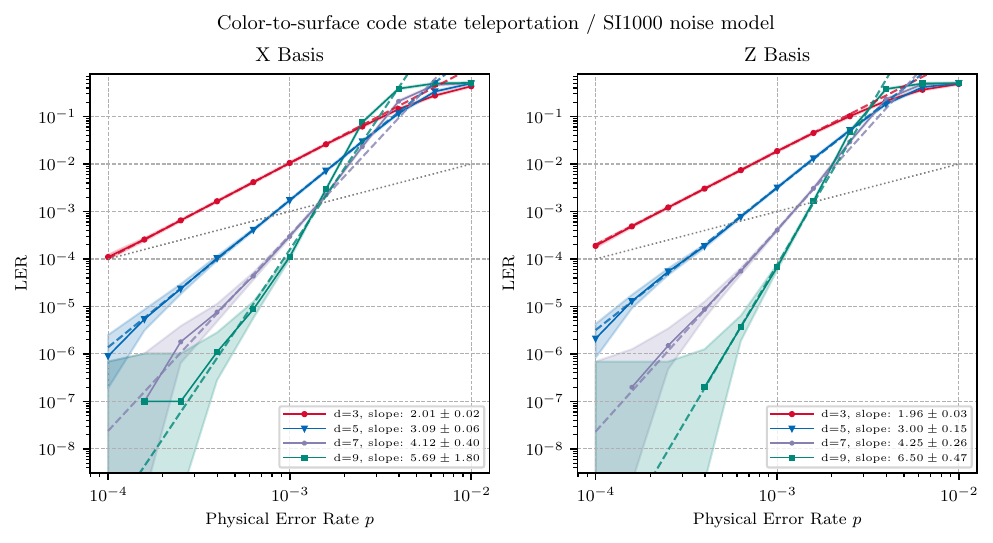}
    \caption{Logical error rates for teleporting logical Pauli-$X$ and $Z$ basis states from color
    code to surface code. Experiments were conducted in \texttt{Stim}~\cite{gidney2021}, with
    distances $d\in\{3,5,7,9\}$ with up to $10^{6}$ shots or $5 \cdot 10^{3}$ logical errors,
    whichever occurs first. Under the SI1000 noise model~\cite{gidney2021c} and
    \texttt{Tesseract} (short-beam) decoding configuration, we recover the expected asymptotic
    behavior and reach a threshold of $p\approx 3.1 \cdot 10^{-3}$.}
    \label{fig:c2s_scaling_results}
\end{figure}

We numerically benchmarked the circuits by simulating state teleportation of the Pauli-$X$ basis
state $\ket{+_L}$ and the Pauli-$Z$ basis state $\ket{0_L}$ in \texttt{Stim}~\cite{gidney2021}. We
collected $10^6$ shots using the SI1000 noise model~\cite{gidney2021c} for distances $d\in\{3,5,7,9\}$ in
the noise range of $p \in [10^{-4}, 10^{-2}]$. We decoded the shots with \texttt{Tesseract} in the
short-beam configuration. The results are shown in Fig.~\ref{fig:c2s_scaling_results}. The circuits
reach a threshold of $p\approx 3.1 \cdot 10^{-3}$ and recover below-threshold slopes that match the
expected asymptotic behavior.

\subsection{Yoked Memory Interface}
\label{sec:c2s_yoked}

In large-scale quantum algorithms, qubits can idle for long durations. Hence, large-scale
quantum computers are expected to have dedicated memory areas that trade off fast access and fast
computation for qubit-efficient storage~\cite{gidney2025factor}. A major benefit of using surface
codes inside such memory areas is that they can be stored densely and efficiently via
yoking~\cite{gidney2025a, low2026denser}.

\begin{figure}[t]
    \centering
    \includegraphics[width=\columnwidth]{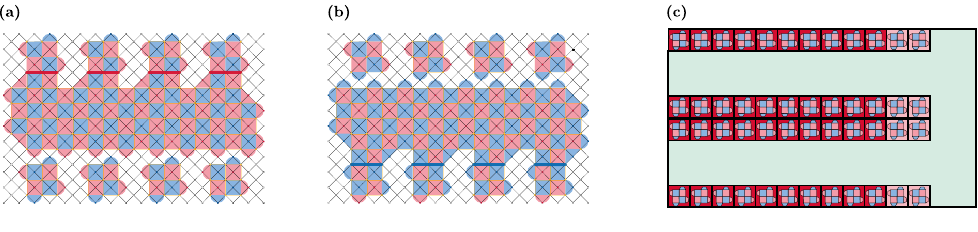}
    \caption{1D-yoked surface code. Example of two yoke rows with $n=4$ and $d=3$ inner surface code
        patches. The stabilizers $S_X$, $S_Z$ of the outer yoke code are joined $X$ or $Z$ checks
        over all inner surface code qubits in a yoke row. The checks are measured with multi-qubit
        lattice surgery via the shared workspace row in the middle. \textbf{(a)}~$S_X$ check on the
        top yoke row. \textbf{(b)}~$S_Z$ check on the bottom yoke row. \textbf{(c)}~Hot storage
        layout: Each red square represents a distance $d$ surface code qubit, and each row of
        red squares represents one yoke code. The number of dark red squares is the number of
        available logical qubits, and the number of light red squares represents the overhead of
        surface code qubits required for yoking. The green areas represent routing hallways that
        are used as workspace for yoke checks and to access the stored yoked qubits.}
    \label{fig:yoke_ov1}
\end{figure}

The core idea of yoked surface codes is to concatenate logical surface code qubits with simple,
dense outer codes. For 1D-yokes, $n$ (with $n$ even) surface code qubits are arranged in a row and
concatenated with an \emph{outer} $[[n,n-2,2]]$ quantum parity check code. The two stabilizers $S_X,
S_Z$ of the outer code are X and Z parity checks over the entire row of surface codes:
\begin{align}
    S_X &= X_0\dots X_{n-1} \\
    S_Z &= Z_0\dots Z_{n-1}
\end{align}
where $X_i, Z_i$ are the logical $X$ and $Z$ operators of the $i$-th inner surface code qubit. The
logical $\Bar{X_j}, \Bar{Z_j}$ operators of the $n-2$ outer qubits are pairs of inner surface code
logicals:
\begin{align}
    \Bar{X_j} & = X_j X_{n-1} \\
    \Bar{Z_j} & = Z_j Z_{n-2}
\end{align}
Since each $X_i$ has weight $d$, $\Bar{X_j}$ has weight $2d$ (similar for $Z_i$ and $\Bar{Z_j}$).
Therefore, 1D-yoking doubles the distance of surface codes at the constant overhead of two surface
code qubits. While yoking can in principle be applied in higher dimensions, in this work we only
consider the 1D case.

Explicitly measuring the $n$-qubit yoke stabilizers $S_X, S_Z$ is impractical on quantum computers
with local connectivity. Instead, because the inner qubits are surface codes,  the stabilizers can
be measured efficiently via multi-qubit lattice surgery.

Implementing a joint lattice surgery on a yoke row requires a row of auxiliary patches as extra
workspace. Fig.~\ref{fig:yoke_ov1} shows an example of an $S_X$~\textbf{(a)} and $S_Z$~\textbf{(b)}
yoke check. This workspace overhead can be kept manageable by leveraging that outer yoke
stabilizers have to be measured less frequently than the inner surface code stabilizers. Thus,
multiple data rows can share one auxiliary row on which they sequentially run their outer checks.
The densest variant of the yoked surface code uses only a single workspace row, sacrificing check
frequency and accessibility of individual yoked qubits.  In contrast, with extra workspace in the
form of hallways, yoked qubits can be accessed more easily at the cost of storage density (see
Fig.~\ref{fig:yoke_ov1}~\textbf{(c)}).  Combining these variants builds a hierarchy of cold and hot
storage, where data is transferred between storage types depending on when and how often it needs to
be accessed.

The transition between the color code and the yoked surface code occurs at the border between hot
storage and the compute area. In the hot storage, every second pair of rows is separated by an
access hallway. The hallway has a height of $\approx 2d$, where $d$ is the distance of an inner
surface code patch, to carry a $2d$ logical $\Bar{X_j}$, $\Bar{Z_j}$ of the yoked qubits. It
measures the yoke checks of the row above and below it, as shown in Fig.~\ref{fig:yoke_ov1}.
\begin{figure}[t]
    \centering
    \includegraphics[width=\columnwidth]{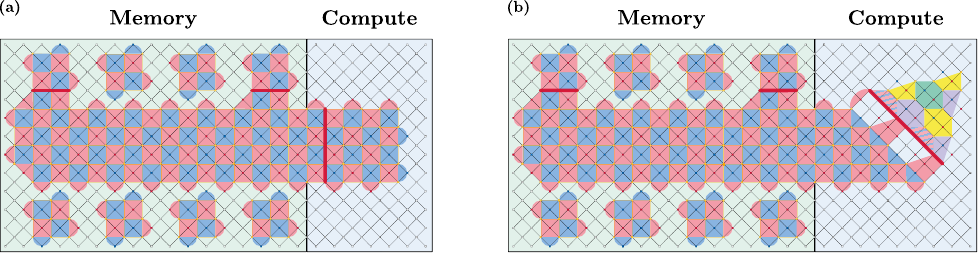}
    \caption{Accessing yoked memory: $XX$ lattice surgery between yoked surface code memory and a
        surface code~\textbf{(a)} or color code~\textbf{(b)} compute qubit. The black line marks the
        boundary between the memory area on the left and the compute area on the right. A logical
        qubit of a stored yoked qubit can be accessed by attaching the two inner surface code
        patches to the access hallway on the memory side and attaching the compute qubit to the
        hallway at the boundary. For the color code, the interface to the yoked storage reduces to
        performing lattice surgery with a regular surface code patch.}
    \label{fig:yoke_surgery}
\end{figure}

A yoke check consists of the yoke-stabilizer measurements and patch-rotations to expose both
$X$ and $Z$ boundaries of the inner qubits.  All steps together take $10d$ rounds per row, so each
hallway is occupied by checks for $20d$ rounds. With an assumed cycle time of $50d$ rounds, we can
use the remaining $30d$ rounds to access the stored data via lattice surgery. For instance, we can
perform a joint logical $XX$ operator measurement via lattice surgery between the logical
$\Bar{X_j}$ of a yoked qubit and the $X_C$ logical of a qubit in the compute area by connecting the
hallway to $X_C$ and both $X_j$ and $X_{n-1}$ of the inner surface code patches.

Qubits in the compute area only interact with the yoked storage via the access hallway and
\emph{never} directly with the inner qubits in the yoke rows. The yoked memory interface,
provided by the hallway, replicates a standard surface code patch with the same distance as a compute
qubit patch. Hence, for a color code compute qubit, we can reuse the general procedure of
color-to-surface code lattice surgery described in Sec.~\ref{sec:c2s_tele_scaling}: extend the end
of the access hallway according to Fig.~\ref{fig:scaling_overview} to align surface and color code
boundaries and then use the tailored circuits from Fig.~\ref{fig:scaling_circuits} to extract
the joint logical at the seam. As we introduce no new types of stabilizer measurements, all
previously shown circuits can also be used for the yoke scenario. The surface code stabilizers
follow a diagonal schedule~\cite{kishony2026}, which prevents malign hook errors that reduce code
distance in the access hallway. Figure~\ref{fig:yoke_surgery} shows lattice surgery between yoked
memory and compute area for the cases of the compute qubit as a surface code (a) and as color code
(b) for $d=3$ and $n=4$.

\begin{figure}[t]
    \centering
    \includegraphics[width=\textwidth]{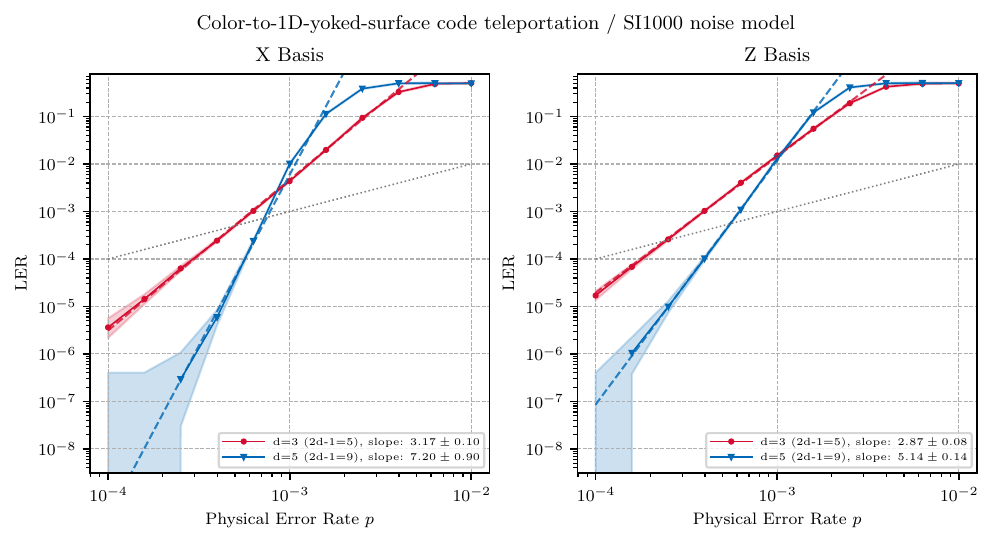}
    \caption{Logical error rates for teleporting logical Pauli-$X$ and $Z$ basis states from color
        code to yoked surface code. Simulations were conducted in \texttt{Stim}~\cite{gidney2021},
        with distances $d\in\{3,5,7,9\}$ with up to $10^{6}$ shots or $5 \cdot 10^{3}$ logical errors,
        whichever occurs first. Under the SI1000 noise model~\cite{gidney2021c} and
        \texttt{Tesseract} (short-beam)
        decoding configuration, we recover the expected asymptotic behavior and
        reach a threshold of $p\approx 10^{-3}$ and $p\approx 1.6 \cdot 10^{-3}$ for the $X$ and $Z$
        basis.}
    \label{fig:c2y_results}
\end{figure}

We benchmarked the proposed teleportation from color code to yoked surface code in simulation. Using
the SI1000 noise model~\cite{gidney2021c}, we collected $10^6$ shots for both $\ket{0_L}$ and
$\ket{+_L}$ across a physical noise range of $p \in [10^{-4}, 10^{-2}]$. We decoded the shots
using \texttt{Tesseract} in the short-beam configuration. We sampled inner surface code patch distances of
$d_\text{inner}\in\{3,5\}$ corresponding to $d_\text{cc}\in\{5,9\}$ of the color code patch. The logical
circuit consists of an initial outer yoke check, followed by the mixed code surgery and a final outer
yoke check, where each of the three steps takes $2d_\text{inner}$ rounds. The results are shown in
Fig.~\ref{fig:c2y_results}: We reach a threshold of $p\approx 10^{-3}$ in the $X$ basis and a
slightly better $p\approx 1.6 \cdot 10^{-3}$ for the $Z$ basis. Below the threshold, we obtain
slopes that match the expected effective code distance.

\FloatBarrier

\subsection{Stability Simulations for the Mixed Merge}
\label{sec:scaling_stab_sim}

In addition to memory simulations, we also perform stability simulations. A stability experiment is
designed to benchmark the accurate measurement of a product of multiple stabilizers within the same
round. This is the dual of the memory experiment and benchmarks a quantum computer's
ability to move quantum information in space rather than in time. In particular, such a product of
stabilizers appears in lattice surgery, where they together determine the joint logical measurement
outcome.

Compared to a memory experiment, the boundaries for a stability experiment are chosen such that
no logical information is stored; instead, in the absence of errors, there is a deterministic
stabilizer product at each round. In the case of the surface code, this boundary choice corresponds
to a surface code patch with only $X$- (or $Z$-) type boundaries. In the pure $X$-boundary case, this
means that the product $\prod_i S^X_i = 1$ in the absence of noise, where $S_i^X$ is an $X$-type
stabilizer generator. The stability experiment was first proposed by~\cite{gidney2022stability} for
the rotated surface code and the color code. Recently, a rotated surface code stability experiment
was demonstrated on Google's Willow chip~\cite{eickbusch2026}, while a compass code stability
experiment has been demonstrated on IBM's Heron~\cite{mclauchlan2026}.

\begin{figure}[t]
    \centering
    \includegraphics[width=\textwidth]{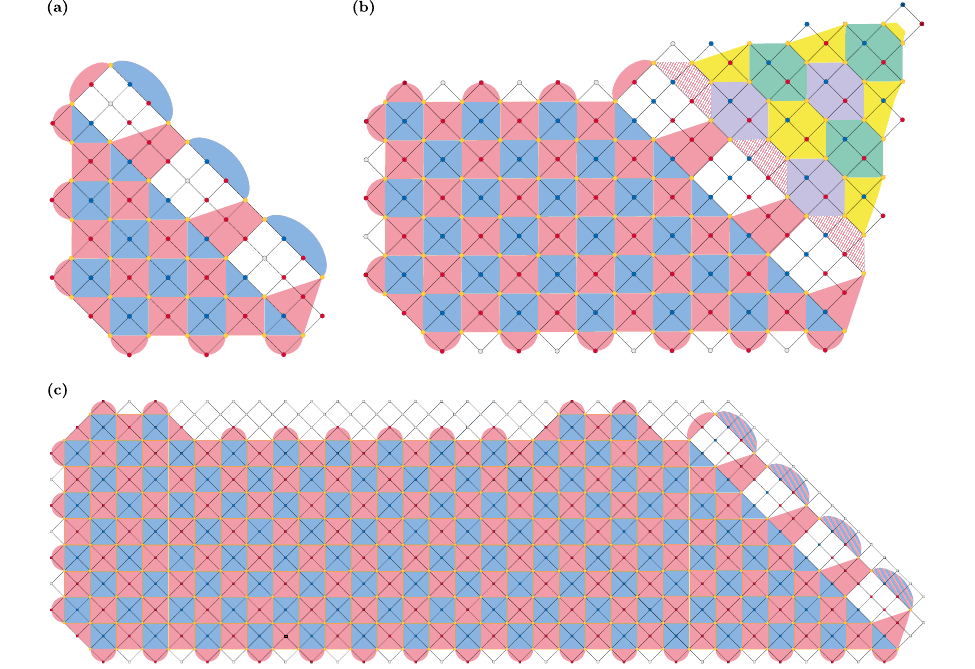}
    \caption{Stability experiment layout of a joint XX measurement between a color code and a
        surface code. \textbf{(a)}~considers the layout between the closest logical representatives
        of the color code and rotated surface code. \textbf{(b)}~shows the stability experiment
        when the furthest logical representatives are chosen, which illustrates a typical scenario
        in which previous lattice surgery steps have fixed the logical representative on the
        opposite side of the patch for both the color code and the surface code.  In this case,
        determining the branch of the joint logical measurement requires multiplying the relevant
        stabilizer measurement outcomes across the entire patch.  On the color code's side, only the
        green and yellow stabilizers contribute to the preserved stabilizer product.
        \textbf{(c)}~considers the layout between the closest logical representatives of the color
        code and yoked surface code.}
    \label{fig:stab_layouts}
\end{figure}

Combining the surface code and color code stability simulations defined
in~\cite{gidney2022stability}, we define stability simulations for a mixed merge.  In
Fig.~\ref{fig:stab_layouts} we present layouts for color-to-surface code for two choices of
locations for the logical representatives, as well as the layout for color-to-yoked-surface code for
one choice of logical representatives. An additional color-to-yoked-surface code stability layout
is shown in Fig.~\ref{fig:c2y_far_stab} in Sec.~\ref{sec:add_fig}.

\begin{figure}[t]
    \centering
    \includegraphics[width=\textwidth]{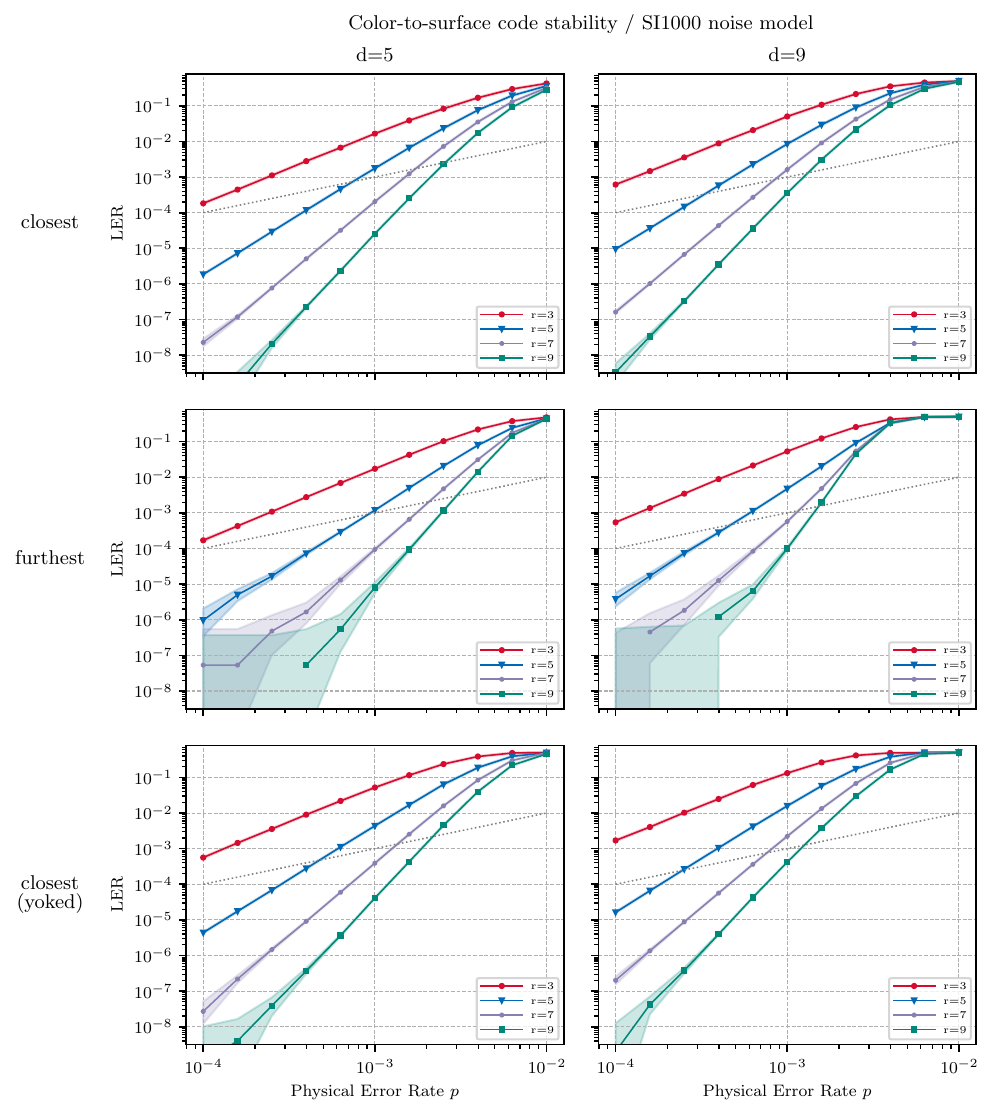}
    \caption{Logical error rates for color-to-(yoked)-surface code stability experiments.
        Simulations were conducted in \texttt{Stim}~\cite{gidney2021} under the SI1000 noise model
        for distances $d\in\{5,9\}$ (corresponding to $d_\text{inner}\in\{3, 5\}$ for the yoked surface
        code) and $r\in\{3,5,7,9\}$. Each row shows the results of the corresponding stability layout
        shown in Fig.~\ref{fig:stab_layouts}.}
    \label{fig:c2s_stab_results}
\end{figure}

We benchmarked the stability experiments in simulation using the SI1000 noise
model~\cite{gidney2021c}. We compared both distances $d\in\{3,5,7,9\}$ and yoked surface code distances
$d_\text{inner}\in\{3,5\}$, for $r\in\{3,5,7,9\}$ rounds of stability in the $X$ basis.
Fig.~\ref{fig:c2s_stab_results} shows the results for $d=5,9$ color-to-surface code stability for
both choices of logical representatives and the corresponding $d_\text{inner}\in\{3,5\}$
color-to-1D-yoked-surface code stability for the closest logical representatives. The results for
all $d\in\{3,5,7,9\}$ of the color-to-surface code stability simulations are shown in
Sec.~\ref{sec:app_stab_res}. The decoding of the experiments on closest logical representatives is
matchable, while the experiments on furthest logical representatives include non-matchable color code
detector events. We sampled up to $10^{10}$ shots using \texttt{PyMatching} for the matchable
stability experiments, but only $10^{7}$ shots using \texttt{Tesseract} in the short-beam
configuration for the non-matchable stability experiments (or $5 \cdot 10^{3}$ logical errors,
whichever occurs first).

\FloatBarrier

\section{Effective Logical Error Rate Model}
\label{sec:cost}

The simulations in the previous section provide useful information about the logical error rates for
teleportation between different codes.  However, for larger logical circuits, these simulations
become increasingly costly. In fault-tolerant compilation and optimization, it is also valuable to
have quick estimates of the logical error rates expected from different choices.

In this section, we explore how well a simple, effective model for logical error rates compares to
simulation. In Appendix~\ref{sec:app_LER_trade-off}, we show an example illustrating how such a model
can be used in optimization, considering a setting with lower idle error rates in storage and
optimizing the total logical error rate during a period of idling.

In a logical circuit that is divided into different components $i=1,\ldots,N$ with known logical error
rates $\epsilon_i$ (for instance, rounds of logical idle), we estimate the total logical error rate
as the probability of having an overall odd number of logical errors across the different components
of the circuit:
\begin{equation}
    \label{eq:LER_composition}
    1-2\epsilon_{\rm tot} = \prod_{i=1}^{N} \left(1-2\epsilon_i\right).
\end{equation}

\begin{figure}
    \centering
    \includegraphics{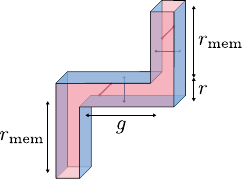}
    \caption{Illustration of teleportation circuit used to validate logical error rate composition.
    Red error strings affect the $Z$ basis teleportation, blue error strings affect the $X$ basis
    teleportation. The gap is counted in units of $d$, so that the gap width is $dg$.}
    \label{fig:LER_composition}
\end{figure}

To test how well the estimate in Eq.~\ref{eq:LER_composition} reproduces the logical error rate
of a circuit, we consider the teleportation protocol shown in Fig.~\ref{fig:LER_composition}. To
leading order in $p$, contributions can be approximated by the shortest non-trivial error strings,
such as those shown in the figure, while contributions from ``diagonal'' error strings that extend
in both space and time are subleading. This means that any error strings that span across multiple
rounds of logical idle, or multiple units of spatial transport, are subleading.

Based on which error strings affect a logical qubit teleported in the $X$ or $Z$ basis, as
illustrated in Fig.~\ref{fig:LER_composition}, we define the following estimates of the logical
error rates in the $X$-basis and the $Z$-basis for the teleportation protocol:
\begin{equation}\label{eq:LER_estimates}
    \begin{aligned}
        \epsilon_{X,1}
            &= \frac{1}{2}\left[
                1 -
                (1-2\epsilon_{\mathrm{mem, X}})^{2r_{\mathrm{mem}}+2r}
                (1-2\epsilon_{\mathrm{stab, X}})^{dg}
                (1-2\epsilon_{\mathrm{SPAM, X}})
            \right], \\
        \epsilon_{X,2}
            &= \frac{1}{2}\left[
                1 -
                (1-2\epsilon_{\mathrm{mem, X}})^{2r_{\mathrm{mem}}}
                (1-2\epsilon_{\mathrm{stab, X}})^{d(g+2)}
                (1-2\epsilon_{\mathrm{SPAM, X}})
            \right], \\
        \epsilon_{Z}
            &= \frac{1}{2}\left[
                1 -
                (1-2\epsilon_{\mathrm{mem, Z}})^{2r_{\mathrm{mem}}+r(g+2)}
                (1-2\epsilon_{\mathrm{SPAM, Z}})^{g+2}
            \right].
    \end{aligned}
\end{equation}
where $d$ is the code distance, $r_{mem}$ is the number of memory rounds, $r_{stab}$ is the number
of surgery rounds, and $g$ is the number of gap patches, and $\epsilon_{\rm SPAM}$ is a time
boundary (SPAM) contribution. Notably, timelike errors affect only the $X$ basis, so
$\epsilon_{\rm stab}$ appears only in the $X$-basis estimates. As a simplification, we treat the
corners of the pipe diagram as either temporal or spatial pipes, resulting in the two $X$-basis
estimates $\epsilon_{X,1}$ and $\epsilon_{X,2}$. The different SPAM contributions are set to
reflect which data qubit readouts are used for which logical observable; in particular, for the $Z$
basis, data qubit readouts from the merge region contribute.

\begin{figure}[t]
    \centering
    \includegraphics{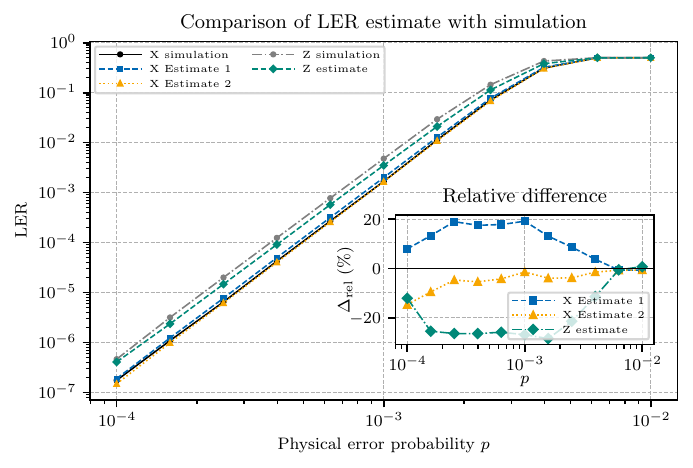}
    \caption{Comparison of logical error rate estimate from the effective model in
    Eq.~\ref{eq:LER_estimates} with simulation results for distance-7 surface-to-surface code
    teleportation circuits. Geometry as in Fig.~\ref{fig:LER_composition} with
    $r_{\mathrm{mem}}=28,\ g=7,\ r=8$. Insert shows relative difference $\Delta_{\rm rel}$
    between estimates and simulation in percent.}
    \label{fig:d7_teleportation_example}
\end{figure}

To benchmark the composition of logical error rates, we simulate teleportation circuits with four
choices of $(r_{\rm mem},g)$: $(3d, d-2), (3d, d), (4d, d-2), (4d,d)$, at $d=5,7$. For each choice,
we consider both $r=d$ and $r=d+1$ merge rounds. We compare the resulting logical error rate to the
estimates. For the estimate, $\epsilon_{\rm{mem}}, \epsilon_{\rm stab}, \epsilon_{SPAM}$ are
extracted from memory and stability simulations for $r_{\rm mem} = d, 2d,\ldots,6d$ and $g=1,2,\ldots,6$.
As in the teleportation circuit, both $r=d$ and $r=d+1$ merge rounds are considered for the
stability simulations. (Note that since $\epsilon_{\rm stab}$ is fitted against $g$ for fixed $r$,
$r$ does not appear in the exponent of the stability contribution in the above estimate). The
fitting method is described in Appendix~\ref{sec:app_cost_estimation}. An example comparison of
estimate and simulation at $d=7$ is shown in Fig.~\ref{fig:d7_teleportation_example}. Relative
differences $(\epsilon_{\rm est} - \epsilon_{\rm sim})/\epsilon_{\rm sim}$ between estimate and
simulation across all combinations of parameters considered are shown in
Appendix~\ref{sec:app_cost_estimation} Fig.~\ref{fig:teleportation_differences}. The largest
relative differences are about $\pm 30\%$. These are observed at low $p$, where the division by
small logical error rates amplifies absolute differences the most. Importantly, between the example
geometries considered, neither the signed average nor the worst-case relative difference increases
with $r_{\rm mem}$ and $g$, as shown in Table~\ref{tab:teleportation_geometry_comparison}.

\section{Discussion \& Outlook}
\label{sec:discussion}

Experiments in early fault-tolerant operations, even when not reaching break-even compared to the
corresponding physical baselines, provide important insights into challenges and promising
strategies for future work. In our demonstration of lattice surgery between a rotated surface code
and a triangular color code, we identify several strategies to combat high noise levels. To
tailor the circuits to the IQM Emerald QPU, where resets are implemented via measurements followed
by classical corrections and where readouts are noisier than other components, we augment the
lattice surgery with distance $d=2$ repetition codes. This strategy can be contrasted with the proposal in
Ref.~\cite{eickbusch2026} to perform $d+1$ or $d+2$ rounds of lattice surgery, rather than $d$,
to compensate for stronger timelike error contributions: in the circuit we propose, no
additional time overhead is incurred. Another key ingredient for improved outcomes is better
decoding. Post-selection based on neural network decoder uncertainty enables a trade-off (up to a
certain point) between logical error rate and number of surviving shots. Even without
post-selection, the neural network decoder performs on par with \texttt{Tesseract}, but with
substantially faster runtime.

Beyond the hardware-experiment setting, the color-to-surface code layout in
Fig.~\ref{fig:scaling_overview} does not leave enough space for auxiliary qubits to improve all
relevant readouts with repetition codes. Still, in other layouts and with other code combinations,
this strategy could potentially be generalized to larger distances. Meanwhile, for applications that
involve color code to surface code lattice surgery at smaller distances, notably magic state
cultivation with lattice surgery escape, this technique could be applied directly.

Optimization in multi-code settings involves multiple considerations. For example, even if
the number of available qubits could support a less dense storage in principle, increasing storage
density frees up space for more parallelization. Different compilation choices for a given
computation would also affect the overall logical error rate. Here, we find that data from memory
and stability experiments, which are cheap to run compared to larger circuits, can be combined into
an effective model that, despite its simplicity, can give a reasonably accurate estimate of the
logical error rate of the larger circuit. Refined models that keep the ingredients cheap
while further improving the accuracy would be useful for future compilers.

Finally, for larger-scale applications, fast decoding is vital. The neural network decoder
architecture presented in this work is coder-agnostic, and the construction can be readily extended
to other mixed-code operations. However, we expect that further innovation would be required for
training the decoder for larger circuits. For mixed-code decoding, decoders adapted to different
codes (such as decoders leveraging the matchability of surface codes) could also be combined through
decoding frameworks such as \texttt{FusionQ}~\cite{zhou2026a}.  Similar to complementary gap
post-selection, a neural network's confidence can be used to filter out uncertain cultivation of
magic states, with or without lattice surgery escape.

\section*{Author contributions}
HH implemented and analyzed all hardware experiments with input from MS on circuit construction, and
designed and implemented the neural network decoder and the sliding-window lookup table decoder. MS
wrote all the circuit simulation code, executed and analyzed the simulations. EM and LGS conceived of and
supervised the project, and evaluated the usage of an effective logical error rate model. All
authors contributed to the evaluation and discussion of results as well as the writing of the manuscript.

\section*{AI Disclosure Statement}
We used AI models (Gemini 4 Neon, Claude Sonnet 5.4, DeepSeek V4.1-Flash, GLM 5.3-Flash, MinMax M3)
to assist with the implementation of the code for this study. All implementations were performed
under instruction and supervision of the authors, resulting code was verified, tested and integrated
by the authors. No AI was used for writing this manuscript.

\section*{Data and Code Availability}
All quantum circuits executed in simulation and on IQM Emerald as well as the related decoding data
are available at \href{https://doi.org/10.5281/zenodo.25439904}{10.5281/zenodo.25439904}. Further
data and implementation details can be made available upon reasonable request to the corresponding
author.

\section*{Acknowledgements}
The authors thank IQM for their generous support, and especially Max Haeberlein, Florian Vigneau,
Francisco Revson Fernandes Pereira, Pedro Parrado, and Aniket Rath  both in providing hardware time
and in sharing their expertise and feedback through multiple discussions. We also thank Florian Vigneau
and Aniket Rath for feedback on the manuscript.
The authors thank the
Digital Research Alliance of Canada for providing access to high performance compute resources.

HH acknowledges funding by the German Federal Ministry for Research, Technology and Space (BMFTR)
and the German Aerospace Center (DLR e.V.) in the project QuaSA through grant no. 01N124254B.  MS
acknowledges funding by the German Federal Ministry for Research, Technology and Space (BMFTR) and
the VDI Technologiezentrum GmbH (VDI) in the project EQUIP through grant no. 13N17886.  EM
acknowledges funding by the German Federal Ministry for Research, Technology and Space (BMFTR) and
the VDI Technologiezentrum GmbH (VDI) in the project EQUIP through grant no. 13N17885, and QuaSA
through grant no 01N124254A. During the first part of the work, LGS was supported by a
Leverhulme-Peierls Fellowship at the University of Oxford, funded by grant no. LIP-2020-014.

\section*{Competing Interests}
HH holds a position of IQM's publicly traded stock and declares no further financial or
non-financial competing interest. MS, EM, and LGS declare no competing financial or non-financial
interests.

IQM provided access to their quantum computers as well as guidance and feedback on system usage and
experiment setup and execution. The authors retained control and ownership over the design,
execution and evaluation of this study. All views expressed in this paper are of the authors.

\appendix

\FloatBarrier
\clearpage

\section{Quantum Memory Scaling \& Runtime}
\label{app:mem_scaling}

\begin{figure}[h]
    \centering
    \includegraphics[width=\columnwidth]{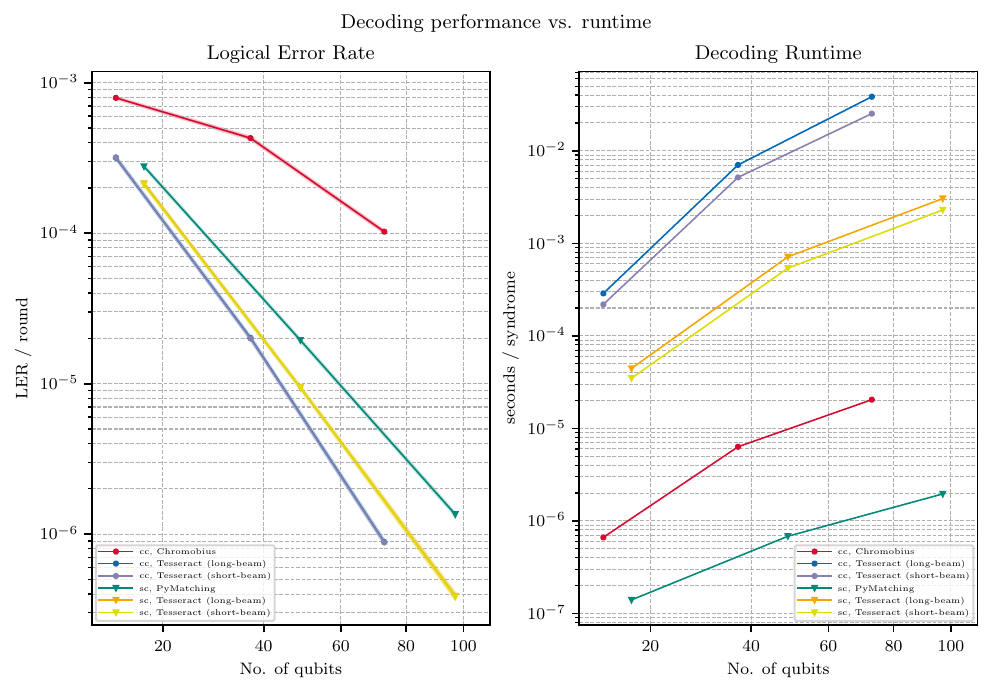}
    \caption{Comparison of decoding performance and decoding runtime for the color code and
    surface code at distance $d\in\{3,5,7\}$ under the SI1000 noise model at $p=0.0005$ error
    rate for various decoder configurations.}
    \label{fig:mem_scaling}
\end{figure}

We compared the decoding performance relative to decoding runtime in a low noise regime for the
color code and surface code under the SI1000 noise model for \texttt{Tesseract}~\cite{beni2025} with
its short and long search beam configurations, \texttt{PyMatching}~\cite{higgott2025} for the
surface code and \texttt{Chromobius}~\cite{gidney2023} for the color code. For a physical error rate
of $p=0.0005$ the comparison is shown in Fig.~\ref{fig:mem_scaling}. Overall, with
\texttt{Tesseract} in both configurations, we achieve the best logical error round per syndrome
extraction cycle for both codes and comparable performance for the surface code and color code.
As a trade-off, \texttt{Tesseract} takes orders of magnitude longer to decode each syndrome,
compared to \texttt{PyMatching} and \texttt{Chromobius}. The former is the fastest decoder in the
comparison and for the surface code reaches logical error rates not far off from \texttt{Tesseract}.
While \texttt{Chromobius} is reasonably fast, compared to \texttt{Tesseract}, it provides an orders
of magnitude worse decoding performance at distances $d>3$ for the color code.

These findings are congruent with the results in Ref.~\cite{senior2026}, where the authors observed
a similar scaling. Notably, a syndrome extraction round for either of the codes takes at the order
of $10^{-6}$ seconds on a typical superconducting quantum processor, including IQM Emerald. None of
the decoders achieves the necessary throughput to keep pace with that timing requirement for either
code at larger distances.

\clearpage

\section{Neural Network Decoder}
\label{app:nn_decoder}

\begin{figure}[h]
    \centering
    \includegraphics{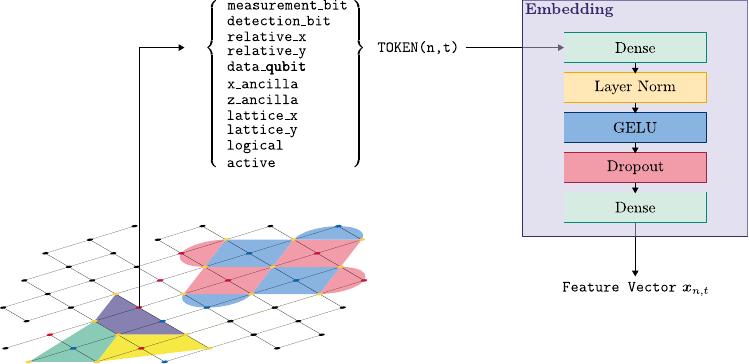}
    \caption{Outline of the input pipeline for circuit measurement and syndrome data. For each cycle
    $t=1,\ldots,T$ and qubit location $n=1,\ldots,N$ of the circuit, we compose a token vector of
    $11$ features. All tokens are processed by the same learned embedding, which is a two-layer MLP
    with GELU activation and dropout. For details, see main text.}
    \label{fig:nn_decoder_input}
\end{figure}

\begin{figure}[h]
    \centering
    \includegraphics{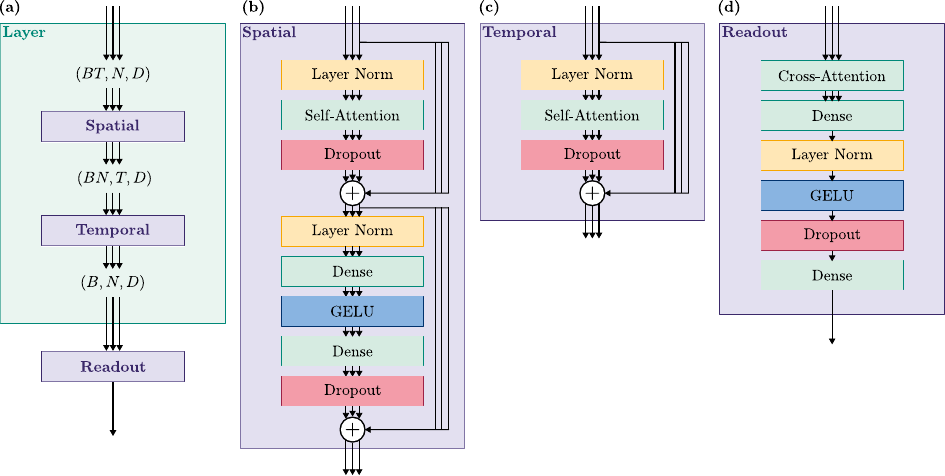}
    \caption{The main network is composed of multiple layers with spatial and temporal
    integration, followed by a readout network~\textbf{(a)}. The spatial integration is done with a
    transformer block attending to all $N$ locations of a cycle~\textbf{(b)}. The temporal integration
    is implemented with bidirectional self-attention over all $T$ cycles for each location~\textbf{(c)}.
    The read-out network performs spatial mixing on the last cycle of the processed
    batch~\textbf{(d)}. For details, see main text.}
    \label{fig:nn_decoder_arch}
\end{figure}

The neural network decoder we use here is similar to the decoders introduced in
Refs.~\cite{bausch2024a} and~\cite{senior2026}. In particular, we also use separate spatial and
temporal integration steps and a comparable encoding and learned embedding for measurement and
syndrome data. Contrary to Refs.~\cite{bausch2024a} and~\cite{senior2026}, we neither require
real-time decoding, streaming decoding, nor the scaling to large distances, which gives us more
flexibility for design decisions on the network architecture.

\subsection{Input Processing}
\label{app:nn_decoder_inp}

The neural network receives $B\in\mathbb{N}$ samples of measurements and detection events from the
execution of the color-to-surface code teleportation circuit for training and decoding. Each
measurement and detector is assigned to one of $N\in\mathbb{N}$ circuit locations corresponding to
the spatial location of a qubit on the device square-lattice grid. Measurements and detection events
are split into $T\in\mathbb{N}$ cycles, which correspond to the syndrome extraction rounds of the
circuit. The final measurement of the data qubits and their related detectors after the last round
of syndrome extraction are considered a separate cycle for the neural network decoder. For each
cycle $t=1,\ldots,T$ and location $n=1,\ldots,N$ we compose a token with $F=11$ features as shown in
Fig.~\ref{fig:nn_decoder_input} with the following inputs:

\begin{table}[h]
    \centering
    \caption{Input token features for location $n=1,\ldots,N$ and cycle $t=1,\ldots,T$.}
    \label{tab:nn_decoder_token}
    \begin{tabular}{lp{8cm}}
        \toprule
        \textbf{Feature} & \textbf{Description} \\
        \midrule
        \texttt{measurement\_bit}
            & The raw measurement output for the qubit, $0$ if it was not measured in the cycle \\
        \texttt{detection\_bit}
            & Detection event for $(n, t)$, set to $0$ if not active in cycle $t$ \\
        \texttt{relative\_x, relative\_y} &
            Relative coordinates of the location mapped into the bounding box of active qubits \\
        \texttt{data\_qubit, x\_ancilla, z\_ancilla} &
            One-hot encoded location type \\
        \texttt{lattice\_x, lattice\_y} &
            Absolute coordinates of the location within the device grid \\
        \texttt{logical} &
            Set to $1$ if the qubit contributes to the logical observable, else $0$ \\
        \texttt{active} &
            Set to $1$ if the location is active in cycle $t$, else $0$ \\
        \bottomrule
    \end{tabular}
\end{table}

To prevent leaking the observable to the decoder during training or inference, data qubits that
contribute to the logical observable of the circuit are masked to $0$. The last step of the input
processing is a two-layer MLP with GELU~\cite{hendrycks2023} activation and dropout which acts
identical on all $B*T*N$ tokens, transforming them to $D\in\mathbb{N}$ dimensional feature vectors.

\subsection{Main Network}
\label{app:nn_decoder_main}

The main network is composed from multiple structurally identical layers followed by a readout
network as shown in Fig.~\ref{fig:nn_decoder_arch}. Each layer performs spatial and temporal
integration across the feature vectors for each sample. The spatial component of the layer is a
transformer block~\cite{vaswani2023} operating across all $N$ locations of each cycle with two
residual branches. The first branch is a multi-head self-attention layer with spatial
bias~\cite{shaw2018} on the lattice coordinates of the feature vector, the subsequent branch a two
layer MLP with GELU activation and dropout. The temporal block of the layer is a bidirectional
multi-head self-attention layer~\cite{wang2018, devlin2019}, that attends to past and future cycles
simultaneously. While both components of the layer are built from self-attention, both operate on
different axis of the data.

After processing multiple layers, the final cycle of the processed batch is forwarded to the
read-out network composed of multi-head cross-attention and two MLP layers, again with GELU
activation and dropout. The readout network performs spatial mixing and has a single logit output,
which is used to predict the Pauli frame update from the measurement data and detection events.

\subsection{Training}
\label{app:nn_decoder_train}

To train the neural network decoder we sample uniformly across all four Pauli $X$ and $Z$ logical
basis states and across eight different noise rates for the SI1000 noise model. The sampling of training
and validation data is done online during training. The model is optimized with a binary
cross-entropy loss, using the AdamW~\cite{kingma2017, loshchilov2018} optimizer with a linear
warm-up for the learning rate schedule followed by a cosine decay~\cite{loshchilov2017} of the
learning rate.

\subsection{Ablations, Hyperparameters, and Implementation}
\label{app:nn_decoder_hyper}

We tried several other network configurations and architectures which performed worse in
terms of either decoding, training performance, or resource usage. This included increasing the dense
layers in the embedding and read-out network, convolution instead of multi-head attention in the
read-out network, LSTM and GRU temporal layers with approximately matched number of parameters as
well as different orderings for spatial and temporal integration steps. Once the general network
structure was set, we tuned the remaining hyperparameters. General model attributes as well as
hyperparameter are summarized in Table~\ref{tab:nn_decoder_hyp}.

\begin{table}[h]
    \setlength{\tabcolsep}{0.8em}
    \centering
    \caption{Neural network decoder hyperparameters \& Configuration.}
    \label{tab:nn_decoder_hyp}
    \begin{tabular}{llrcllr}
        \toprule
        \textbf{Comp.} &
        \textbf{Attribute} &
        \textbf{Value} & &
        \textbf{Comp.} &
        \textbf{Attribute} &
        \textbf{Value} \\
        \cmidrule(lr{.2em}){1-3}
        \cmidrule(lr{.2em}){5-7}
        \textbf{General} & No.\ of parameters & 3.561.633 &&
            \textbf{Spatial}   & No.\ of features       & 256 \\
        & Layers             & 3 & &
            & Attention heads        & 8  \\

        & Training samples   & $10^{9}$ & &
            & Hidden units (MLP)   & 256 \\

        & Validation samples & $10^{4}$ & &
            & Drop-out rate          & 0.13 \\

        & Batch size         & 2,048 & &
            & & \\
        \cmidrule(lr{.2em}){1-3}
        \cmidrule(lr{.2em}){5-7}
        \textbf{Optimizer} & Starting learning rate & $7\times 10^{-4}$ & &
            \textbf{Temporal}  & No.\ of features       & 256 \\

        & Final learning rate    & $10^{-5}$ & &
            & Attention heads        & 8  \\

        & Warm-up steps          & 2\% & &
            & Hidden units (MLP)   & 256 \\

        & Weight decay           & $8\cdot 10^{-4}$ & &
            & Drop-out rate          & 0.05 \\
        & Clip by global norm    & 1.0 & &
            & & \\
        \cmidrule(lr{.2em}){1-3}
        \cmidrule(lr{.2em}){5-7}
        \textbf{Embedding} & No.\ of features       & 256 & &
            \textbf{Read-out}  & No.\ of features       & 256 \\

        & Hidden units (MLP)   & 256 & &
            & Attention heads        & 8 \\

        & Drop-out rate          & 0.05 & &
            & Hidden units (MLP)   & 256 \\

        & & & &
            & Drop-out rate          & 0.05 \\
        \bottomrule
    \end{tabular}
\end{table}

All neural network decoder components were implemented with \texttt{Jax}~\cite{bradbury2018},
\texttt{Flax}~\cite{heek2026}, \texttt{Optax}~\cite{deepmind2020jax} and
\texttt{Orbax}~\cite{deepmind2020jax}. Hyper-parameter tuning was performed with
Optuna~\cite{akiba2019}. Training and tuning were performed on a single compute node on the Nibi
cluster at University of Waterloo with eight Nvidia H100 80\,GB GPUs, two Intel 8570 56 core CPUs and
2000\,GB of main memory.

\clearpage

\section{Look-up Table}
\label{app:lut}

The color to surface code teleportation circuit contains $D = 85$ detecting regions with the
partition $(|D_1|, |D_2|, |D_3|, |D_4|,|D_5|, |D_6|) = (13, 18, 18, 16, 13, 7)$, such that
$\{D_i\}_{i=1}^5$ contains the detectors of the 5 syndrome extraction rounds and $D_6$ the detectors
formed by data qubit measurement. We let $s \in \mathbb{F}_2^D$ be the syndrome with
$\mathbb{F}_2 = \{0,1\}$, and  $s_{D_{k}}$ its restriction to the space
$\mathbb{F}_2^{D_k}$.

To build the look-up table decoder,  we consider for each round $r$ the circuit in which a hardware
calibrated circuit level noise is applied to round $r$ only. Its detector error model, computed with
\texttt{Stim}, is a list $\mathcal{M}_k$ of independent \emph{error mechanisms}. Mechanism
$j\in\mathcal{M}_k$ occurs with probability $p_j$, flips the detectors marked by
$s_j\in\mathbb{F}_2^{D}$, and flips the logical observable if $\ell_j=1$. We also assume at most one
error mechanism per round. Finally, we add to each round a trivial entry $\varnothing$ (``no
error'') with $d_\varnothing=0$, $\ell_\varnothing=0$ and assign the weights
\begin{equation}
  \tilde w_j =
  \begin{cases}
    p_j, & j\in\mathcal{M}_r,\\[2pt]
    \prod_{i\in\mathcal{M}_r}(1-p_i), & j=\varnothing .
  \end{cases}
  \label{eq:weights}
\end{equation}
The weight of a single mechanism is approximated by its marginal probability $p_j$, which omits the
probability that the other mechanisms of the round do not occur. This is an approximation and the
actual weight is given by $p_j\prod_{i\neq j}(1 - p_i)$, but we have $p_i \ll 1$, meaning
$\prod_{i\neq j}(1 - p_i) \approx 1$, and the decoder also relies only on the
relative ordering of the probabilities.  Error weights of degenerate syndromes are summed, which
gives a table for round $r$ with weights
\begin{equation}
  w_r(d,\ell) =
  \sum_{j\in\mathcal{M}_r\cup\{\varnothing\}:\,(s_j,\ell_j)=(s,\ell)}
  \tilde w_j .
\end{equation}
The probability of a logical error class $\ell$, given an observed syndrome ${s}$ found in the table, is
\begin{equation}
  P_s(\ell) =
  \sum_{\substack{(s_1,\ell_1),\dots,(s_6,\ell_6):\\
        s_1\oplus\dots\oplus s_6=s,\\
        \ell_1\oplus\dots\oplus\ell_6=\ell}}
  \;\prod_{r=1}^{6} w_r(s_r,\ell_r).
  \label{eq:recovery}
\end{equation}
and the recovery operation corresponds to
\begin{equation}
  \hat\ell(s)=\operatorname*{\arg\,\max}_{\ell\in\{0,1\}} P_s(\ell),
\end{equation}
whenever a syndrome $s$ can be found in the table.

Evaluating Eq.~\eqref{eq:recovery} term by term is costly, since the number of terms grows
exponentially with the number of rounds. We therefore build up the sum one round at a time. Let
$W_r(\tilde{s},\ell)$ be the total weight of all error combinations from rounds $1,\dots,r$ that
flip the detectors $\tilde{s}\in\mathbb{F}_2^{D}$ and the logical observable by
$\ell\in\mathbb{F}_2$, and that reproduce the syndrome on $D_1,\dots,D_r$.  Since an error cannot
flip detectors of earlier rounds, the detectors in $D_r$ are final after round $r$, therefore any
combination with $\tilde{s}_{D_r}\neq s_{D_r}$ can be discarded. The weights are thus updated as
\begin{equation}
  W_r(\tilde{s},\ell)=
  \begin{cases}
    \displaystyle\sum_{(s',\ell')}
      W_{r-1}(\tilde{s}\oplus s',\,\ell\oplus\ell')\,w_r(s',\ell'),
      & \tilde{s}_{D_r}=s_{D_r},\\[6pt]
    0, & \text{otherwise}.
  \end{cases}
  \label{eq:recursion}
\end{equation}

Any shot for which a recovery operation cannot be found, i.e.\ a shot whose syndrome does not match
any syndrome in the table, is discarded.

\section{Noise Models}
\label{app:noise}

For experiments on hardware and in simulation we use two noise models. Simulation experiments are
executed with a modified SI1000 noise model~\cite{gidney2021c}, whereas a calibrated noise model,
which is structurally based on the SI1000 model, is used as decoding prior for hardware experiments.
The noise models are built around two types of error channels, depolarizing noise and bit-flip
noise. Let the symmetric depolarizing channel on $N$ qubits $\boldsymbol{\Phi}_{DP}(p,N)$ be defined
as~\cite{nielsen2010}
\begin{equation}
    \boldsymbol{\Phi}_{DP}(p,N)(\rho) \coloneq (1-p)\rho + \frac{p}{4^{N}-1} \sum_{i} P_{i}\rho P_{i},
\end{equation}
where $\rho$ is a density operator on $N$ qubits and $P_{i}$ are the $4^{N}-1$ Pauli operators on
$N$ qubits, excluding the identity. The single-qubit bit-flip channel $\boldsymbol{\Phi}_{BF}(p)$
in the Pauli-$Z$ basis is defined as~\cite{nielsen2010}
\begin{equation}
    \boldsymbol{\Phi}_{BF}(p)(\rho) \coloneq (1-p)\rho + pX\rho X.
\end{equation}
The available noisy operations under both noise models are specified in Table~\ref{tab:noise_gates}.
The definition is modified from Ref.~\cite{gidney2021c} by adding a noise channel before
and after a measurement, as opposed to only before. This modification is motivated by our circuit
constructions without reset operations at the beginning of each syndrome extraction cycle, making
the measurements non-destructive and hence the possibly disturbed post-measurement state
consequential. Notably, also due to the lack of mid-circuit reset operations, initialization noise
is only considered at the start of the circuit.

\begin{table}[h]
    \centering
    \caption{Noisy gates and rules to apply noise channels to operations for the noise models.}
    \label{tab:noise_gates}
    \begin{tabular}{lp{.75\textwidth}}
        \toprule
        \textbf{Noisy Gate} & \textbf{Definition} \\
        \midrule
        AnyClifford\textsubscript{1}($p$) &
        Any single-qubit Clifford gate, followed by a channel $\boldsymbol{\Phi}_{DP}(p, 1)$. \\
        AnyClifford\textsubscript{2}($p$) &
        Any two-qubit Clifford gate, followed by a channel $\boldsymbol{\Phi}_{DP}(p, 2)$. \\
        Init\textsubscript{$Z$}($p$) &
        Initialize qubit to $\ket{0}$ followed by bit-flip channel with probability $p$. \\
        $M_{Z}(p,q)$ &
        Measurement in the computational basis, preceded by a bit-flip channel with probability $p$
        and followed by a channel $\boldsymbol{\Phi}_{DP}(q, 1)$. \\
        Idle($p$) &
        Apply $\boldsymbol{\Phi}_{DP}(p, 1)$ to a qubit that is not used in the time step. \\
        ResonatorIdle($p$) &
        If a qubit is idle while other measurements are executed in the time step, apply a channel
        $\boldsymbol{\Phi}_{DP}(p, 1)$ \\
        \bottomrule
    \end{tabular}
\end{table}

The SI1000 noise model is governed by a single physical error rate parameter $p$ which is used to
apply noise of different strength relative to $p$ to different operations. The model is inspired by
the typical noise levels on a superconducting quantum processor during a 1000\,ns syndrome
extraction cycle. The calibrated noise model uses the same operations and scaling of noise channels
as the SI1000 model, though with noise rates specified individually per qubit or qubit pair. We list
the gate sets for both noise models in Table~\ref{tab:noise_models}.

\begin{table}[h]
    \centering
    \caption{SI1000 and calibrated noise model gate set definition.}
    \label{tab:noise_models}
    \begin{tabular}{p{0.25\textwidth}p{0.25\textwidth}}
        \toprule
        \multicolumn{2}{c}{\textbf{Noise model}}  \\
        \multicolumn{1}{c}{\textbf{SI1000}} &
        \multicolumn{1}{c}{\textbf{Calibrated}} \\
        \cmidrule(lr{.2em}){1-1}
        \cmidrule(lr{.2em}){2-2}
        AnyClifford\textsubscript{1}($p/10$) &
        AnyClifford\textsubscript{1}$\left(p_{PRX}^{(i)}\right)$ \\
        $CZ(p)$ &
        $CZ\left( p_{CZ}^{(i,j)} \right)$ \\
        Init\textsubscript{$Z$}($2p$) &
        Init\textsubscript{$Z$}$\left(p_{RO}^{(i)}/2.5\right)$ \\
        $M_{Z}(5p, p/10)$ &
        $M_{Z}\left(p_{RO}^{(i)}, p_{PRX}^{(i)}\right)$ \\
        Idle($p/10$) &
        Idle$\left( p_{PRX}^{(i)} \right)$ \\
        ResonatorIdle($2p$) &
        ResonatorIdle$\left( p_{RO}^{(i)}/2.5 \right)$ \\
        \bottomrule
    \end{tabular}
\end{table}

For the calibrated noise model, the noise channel probabilities are defined as~\cite{nielsen2002,
nielsen2010}:
\begin{align}
    p_{PRX}^{(i)} &\coloneq \frac{3}{2} \left( 1 - F_{PRX}(i) \right) \\
    p_{CZ}^{(i,j)} &\coloneq \frac{5}{4} \left( 1 - F_{CZ}(i, j) \right) \\
    p_{RO}^{(i)} &\coloneq 1-F_{RO}(i).
\end{align}
Here $F_{PRX}(i)$ is the PRX-gate fidelity on qubit $i$, $F_{CZ}(i, j)$ the $CZ$-gate fidelity
between qubits $i$ and $j$, and $F_{RO}(i)$ the read-out fidelity on qubit $i$, as determined from
the system's calibration data.

\section{Example of Logical Error Rate Trade-Offs, or: When to Take the Bus}
\label{sec:app_LER_trade-off}

We consider an example where the logical idle error rate in storage is lower than in compute, and
optimization is done only with respect to total logical error rate. More specifically, we consider a
setting where the space efficiency of the yoked surface code is used not to reduce spatial overhead,
but instead to increase the distance in storage.

In terms of optimizing the total logical error rate, when to transfer an idling logical qubit to
storage depends on how long it will idle for, as well as the spatial distance of the transfer. In an
architecture with dedicated regions for compute and storage, the logical qubit's position within
the compute region determines the spatial distance from the memory region.

\begin{figure}[t]
    \centering
    \includegraphics[scale=1]{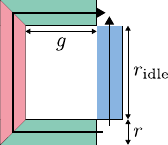}
    \caption{Schematic illustration of two possible paths for a logical qubit. The rightmost path
    represents idling in a compute code, represented in blue. The leftmost path represents transport
    via a transport code, represented in green, and idling in a storage code, represented in light red.}
    \label{fig:LER_composition2}
\end{figure}

We consider a circuit in which a logical qubit is transported across a gap $g$, using $r$ merge
rounds, then idles in a storage code for $r_{\rm idle}$ rounds, and is finally transported back
across the same gap. This estimate is compared to idling in a compute code for $r_{\rm idle}$
rounds. The setup is illustrated in Fig.~\ref{fig:LER_composition2}.  Schematically, we set the
criterion for switching to be that $r_{\rm idle}$ and $g$ must be such that
\begin{equation}
    \epsilon_{\rm switch}(r_{\rm idle},g) \leq \epsilon_{\rm stay}(r_{\rm idle})
\end{equation}
We adapt Eq.~\ref{eq:LER_estimates} to the two circuit alternatives (switch or stay), using the
second estimate for the $X$ basis due to its closer agreement with simulation. We use $\epsilon^{\rm
store}$ for the storage code, $\epsilon^{\rm transp}$ for the transport code and $\epsilon^{\rm
comp}$ for the compute code. A round in the storage code may correspond to a different circuit depth
and wall clock time than one in the compute or transport code; we denote the ratios by $R_{c,s} =
{\rm depth(compute)}/{\rm depth(storage)}$ and $R_{t,s} = {\rm depth(transport)}/{\rm
depth(storage)}$.  Compute code SPAM contributions are not included, as the circuits above are
assumed to be part of a larger computation where the logical qubit is not initialized or read out
immediately before or after.  As a simplification, we do not treat the corners of the merge
separately, but again model them as either spatial or temporal pipes and use values from either the
transport code or the storage code.

The criterion becomes
\begin{equation}
    \frac{1}{2}\left[
    1 -
    (1-2\epsilon^{\rm store}_{\mathrm{mem, X}})^{R_{c,s} r_{\mathrm{idle}}}
    (1-2\epsilon^{\rm transp}_{\mathrm{stab, X}})^{2d(g+2)}
    \right]
    \leq \frac{1}{2}\left[
    1 -
    (1-2\epsilon^{\rm comp}_{\mathrm{mem, X}})^{r_{\mathrm{idle}}}
    \right]
\end{equation}
in the $X$ basis, and
\begin{equation}
    \frac{1}{2}\left[
    1 -
    (1-2\epsilon^{\rm store}_{\mathrm{mem, Z}})^{R_{c,s}
    r_{\mathrm{idle}}+2R_{t,s}r}(1-2\epsilon^{\rm transp}_{\mathrm{mem, Z}})^{2r(g+1)}
    (1-2\epsilon^{\rm transp}_{\mathrm{SPAM, Z}})^{2(g+2)}
    \right]
    \leq     \frac{1}{2}\left[
    1 -
    (1-2\epsilon^{\rm comp}_{\mathrm{mem, Z}})^{r_{\mathrm{idle}}}
    \right]
\end{equation}
in the $Z$ basis.

Solving for the break-even value $r^{BE}_{\rm idle}$ at fixed $g$,

\begin{equation}
    r_{\mathrm{idle}}^{\mathrm{BE},X}(g)
    =
    \frac{
    2d(g+2)\ln\left(1-2\epsilon^{\rm transp}_{\mathrm{stab,X}}\right)
    }{
    \ln\left(1-2\epsilon^{\rm comp}_{\mathrm{mem,X}}\right)
    -
    R_{c,s} \ln\left(1-2\epsilon^{\rm store}_{\mathrm{mem,X}}\right)
    }
\end{equation}
and
\begin{equation}
    r_{\mathrm{idle}}^{\mathrm{BE},Z}(g)
    =
    \frac{
    2R_{t,s}r\ln\left(1-2\epsilon^{\rm store}_{\mathrm{mem,Z}}\right)
    +
    2r(g+1)\ln\left(1-2\epsilon^{\rm transp}_{\mathrm{mem,Z}}\right)
    +
    2(g+2)\ln\left(1-2\epsilon^{\rm transp}_{\mathrm{SPAM,Z}}\right)
    }{
    \ln\left(1-2\epsilon^{\rm comp}_{\mathrm{mem,Z}}\right)
    -
    R_{c,s}\ln\left(1-2\epsilon^{\rm store}_{\mathrm{mem,Z}}\right)
    }.
\end{equation}

\begin{figure}
    \centering
    \includegraphics{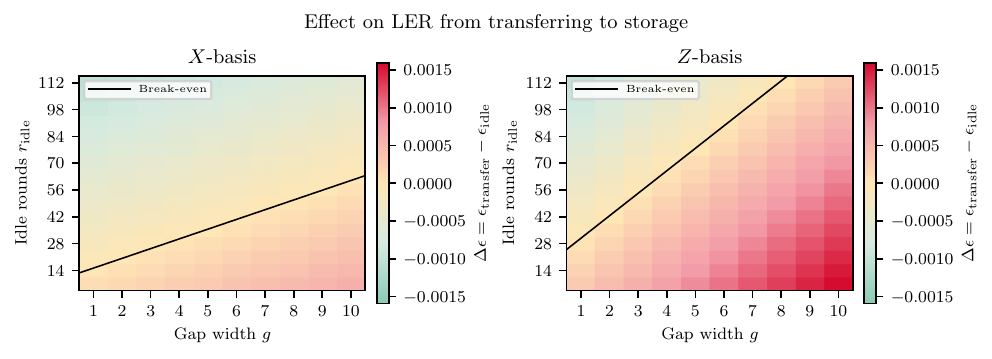}
    \caption{Heat map representing trade-offs in terms of logical error rate when deciding whether or not
    to transfer an idling logical qubit to a storage code. Geometry as in
    Fig.~\ref{fig:LER_composition} (right), with $d=7, p=0.001, r=8$. Green regions represent idle
    times and transport distances for which the logical error rate is lowered by transferring a
    logical qubit to the storage code. Red indicates regions for which it is increased.}
    \label{fig:heat_map}
\end{figure}

These are rough estimates, but can be used to explore qualitatively the trade-off between a lower
$\epsilon^{\rm store}_{\rm mem}$ and the overhead of the transport. As an example, we take the
triangular color code as compute code, the surface code as the transport code (both at $d=7)$ and
the yoked surface code as the storage code (with 4 patches at patch size $d=7$). With $\epsilon^{\rm
comp}_{\rm mem}$ for the color code fitted from simulations (see~\ref{sec:app_cost_estimation}) and
with  ${\epsilon}^{\rm store}_{\rm mem}$ for the yoked surface code estimated from the expressions
provided in Sec. 5.2 of~\cite{gidney2025a}, the trade-off as a function of $r_{\rm idle}$ and $g$ is
shown in Fig.~\ref{fig:heat_map}.

\section{Fitting and estimation}
\label{sec:app_cost_estimation}

To fit $\epsilon_{\rm{mem}}, \epsilon_{\rm stab}, \epsilon_{SPAM}$ based on memory and stability
experiments, we take the ansätze
\begin{equation}
    \epsilon_{\rm tot, mem}(r_{\rm mem})
        = \frac{1}{2} \left[
            1 - (1-2\epsilon_{\mathrm{mem}})^{r_{\rm mem}} (1-2\epsilon_{\mathrm{SPAM}})
        \right]
\end{equation}
and
\begin{equation}
    \epsilon_{\rm tot, stab}(g) =
    \frac{1}{2} \left[
        1 - (1-2\epsilon_{\mathrm{stab}})^{gd} (1-2\epsilon_{\mathrm{bdry}})
    \right].
\end{equation}
Following the method of~\cite{acharya2023} we define the logical fidelity as $F \coloneq
1-2\epsilon_{\rm tot}$ and make a two-parameter linear fit of its logarithm:
\begin{equation}
    \log_{10}F(r) =
    \underbrace{\log_{10}(1-2\epsilon_{\rm SPAM})}_{\rm intercept}
    + r\underbrace{\log_{10}(1-2\epsilon_{\rm mem})}_{\rm slope}
\end{equation}
and equivalently for stability. We note that  $\epsilon_{\rm bdry}$, which accounts for boundary
effects in the stability simulation, is not used in the estimates of logical error rates for logical
circuits, since the stability boundaries differ from those of the circuits.  In comparison
to~\citep{acharya2023} we do not use $\epsilon_{\rm tot} = n_{\rm errors}/n_{\rm shots}$ directly,
but rather use the median of a posterior beta distribution with Jeffrey’s prior. We use the
posterior variance in place of a binomial sampling variance. In a few cases at the largest $p$
value, the variance pushes the estimate above $0.5$, so that it cannot be immediately used within
the logarithm. To deal with this, we apply two different regularizations. In the first, we use a
truncated  posterior beta distribution with Jeffrey’s prior that enforces values below 0.5. In the
second, we exclude values that are not below 0.5. We find that the two regularizations give almost
identical results for the final estimates of logical error rates for the teleportation circuits, and
use the values from first regularization in the estimates.

\begin{table}[h]
    \centering
    \caption{Signed average and worst-case relative differences between analytical estimates and
    simulations, averaged over code distances and surgery-round values for each geometry.}
    \label{tab:teleportation_geometry_comparison}
    \begin{tabular}{lcccccc}
        \toprule
        Geometry
        & \multicolumn{2}{c}{X Estimate 1}
        & \multicolumn{2}{c}{X Estimate 2}
        & \multicolumn{2}{c}{Z estimate} \\
        \cmidrule(lr{.2em}){2-3}
        \cmidrule(lr{.2em}){4-5}
        \cmidrule(lr{.2em}){6-7}
        & Average & Worst
        & Average & Worst
        & Average & Worst \\
        \midrule
        $r_{\rm mem}=3d,\ g=d-2$ & +11.05\% & +26.90\% & -0.71\% & -10.38\% & -18.63\% & -28.30\% \\
        $r_{\rm mem}=3d,\ g=d$ & +10.04\% & +29.10\% & -0.98\% & -14.25\% & -20.55\% & -30.35\% \\
        $r_{\rm mem}=4d,\ g=d-2$ & +8.69\% & +19.05\% & -0.60\% & -10.06\% & -17.20\% & -25.45\% \\
        $r_{\rm mem}=4d,\ g=d$ & +8.13\% & +19.64\% & -0.72\% & -14.60\% & -18.35\% & -28.40\% \\
        \bottomrule
    \end{tabular}
\end{table}

\begin{figure}[t]
    \centering
    \includegraphics{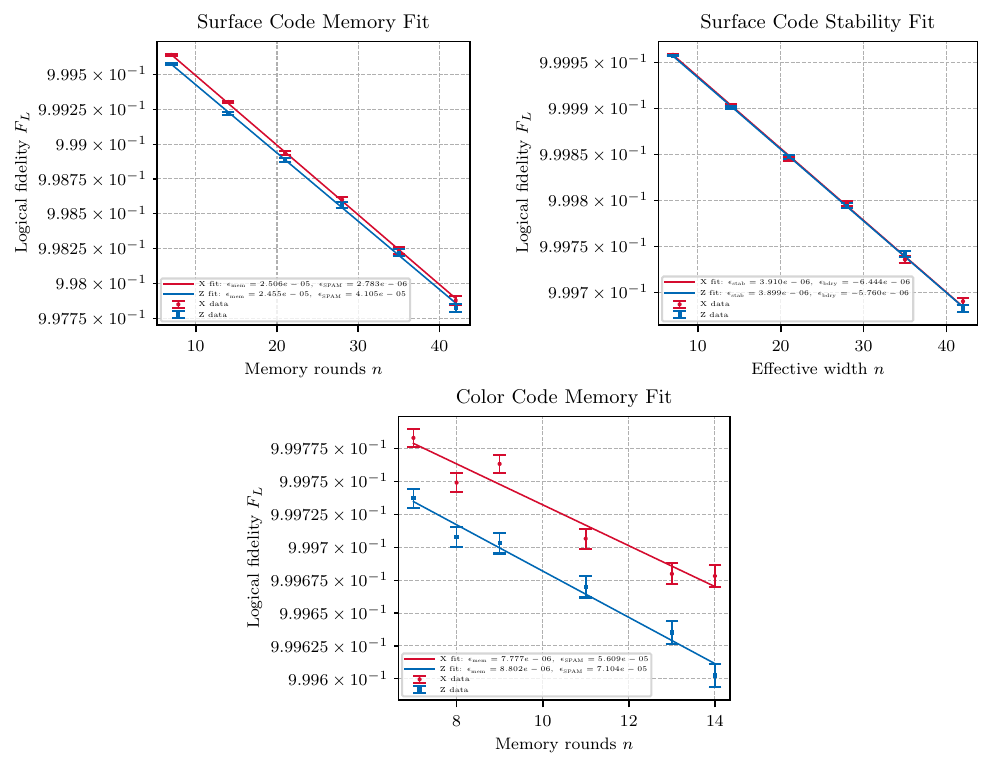}
    \caption{Fits of logical fidelity for surface code memory and stability simulations (top) and
    color code memory simulations (bottom) at distance $d=7$ and $p=10^{-3}$.  Stability simulation
    performed with $r = 8$. Effective width is $n=gd$. Points represent posterior-median fidelities,
    solid curves show the fitted models.}
    \label{fig:memory_stability_fidelity_fits}
\end{figure}

\begin{figure}[t]
    \centering
    \includegraphics{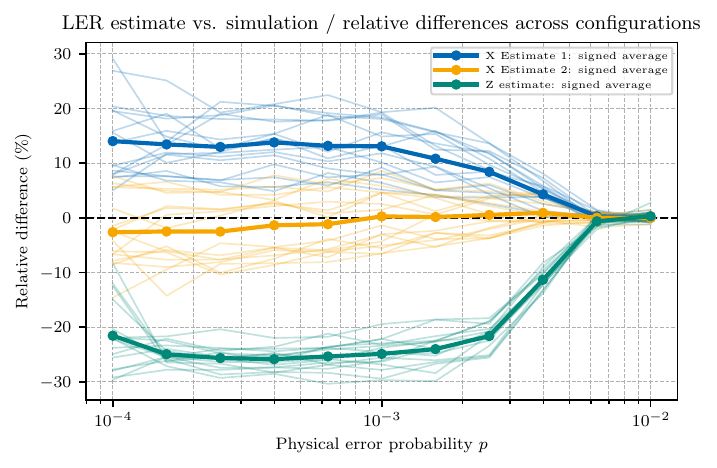}
    \caption{The relative differences in percent between the effective models in
    Eq.~\ref{eq:LER_estimates} and simulation results, for teleportation circuits of the form
    illustrated in Fig.~\ref{fig:LER_composition} with four choices of $(r_{\rm mem},g)$: $(3d,
    d-2), (3d, d), (4d, d-2), (4d,d)$, at $d=5,7$. For each choice, we consider both $r=d$ and
    $r=d+1$ merge rounds. Thick lines show signed averages.}
    \label{fig:teleportation_differences}
\end{figure}

Fig.~\ref{fig:memory_stability_fidelity_fits} shows examples of the fitting for surface code memory
and stability, and for color code memory. The results for the surface code memory fit are close to
the estimate in~\cite{gidney2025a}, which evaluates to $\epsilon_{\rm mem} = 2.286\times 10^{-5}$
for the $d=7$ surface code. Compared to $\epsilon_{\rm mem}$ of the surface code, we observe both
$\epsilon_{\rm stab}$ for the surface code and $\epsilon_{\rm mem}$ for the color code being
noticeably lower. The better stability results stem from the choice of $r=8$ syndrome measurement
rounds in the displayed example, which follows the proposal in Ref.~\cite{eickbusch2026} of performing
$d+1$ merge rounds for stability experiments. (With $r=7$, the fits are $\epsilon_{\rm stab, X} =
1.460\times 10^{-5}$ and $\epsilon_{\rm stab, Z} = 1.416\times 10^{-5}$, respectively.) For the
color code, we partially attribute the better $\epsilon_{\rm mem}$ to decoding via
\texttt{Tesseract} compared to decoding via \texttt{PyMatching} for the surface code.
Fig.~\ref{fig:teleportation_differences} shows the relative differences between the effective models
in Eq.~\ref{eq:LER_estimates} and simulation results, and
Table~\ref{tab:teleportation_geometry_comparison} shows averages and worst case differences between
different geometries, as discussed in Section~\ref{sec:cost}.

\clearpage

\section{ZX-Calculus Derivations}
\label{sec:app_zx}
The merge circuits were derived using ZX-calculus~\cite{coecke2011a}. To derive the correctness of
the non-destructive measurement repetition codes we additionally used the concept of (weighted)
fault-equivalence of ZX diagrams~\cite{rodatz2025b,schmidt2026resource}.
Derivation of the merge $X$ stabilizer circuit on the IQM Emerald system:
\begin{equation}
   \includegraphics[width=.57\textwidth]{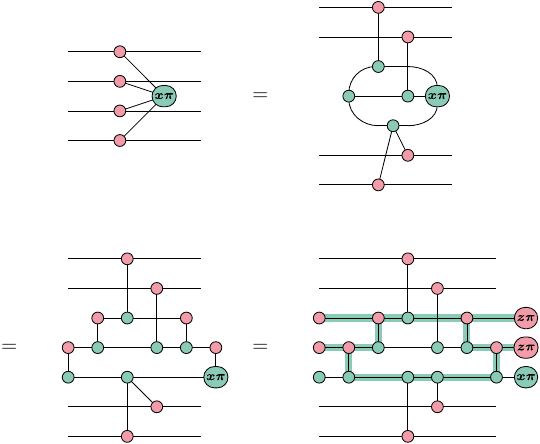}
\end{equation}
We construct an initial GHZ state on the three auxiliary which in the end is also measured out by a
GHZ state measurement. Specifically, the middle auxiliary qubit measures the stabilizer, while the
combined parity of the top and bottom auxiliary qubit measurements forms a new detecting region.
Due to the constraints of plaquette placement and connectivity on IQM Emerald, this detector is
necessary to catch unavoidable malign hook errors.
Derivation of the merge $X$ stabilizer circuit for the generalized color-to-surface-code teleportation:
\begin{equation}
   \includegraphics[width=.57\textwidth]{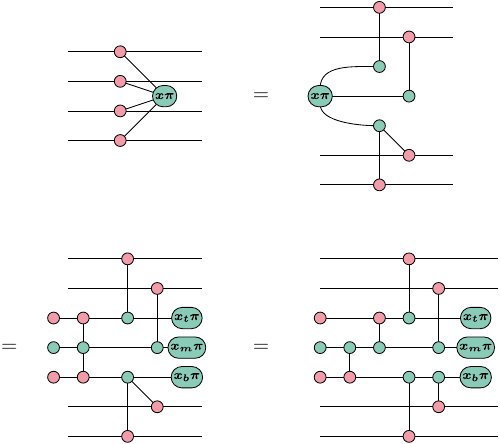}
\end{equation}
In the generalized setting we can prevent malign hook errors via scheduling and connectivity in the
seam. We simplify the IQM Emerald merge $X$ stabilizer circuit by replacing the final GHZ state
measurements with single qubit measurements.  Then, the combined parity $x_t \oplus x_m \oplus x_b$
of the bottom, middle and top auxiliary qubit measurements recovers the $X$ stabilizer measurement.
Derivation of timelike and spacelike measurement repetition codes:
\begin{equation}
   \includegraphics[width=.57\textwidth]{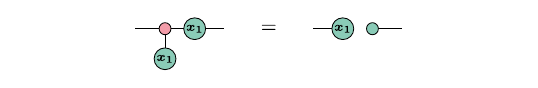}
\end{equation}
A non-destructive measurement followed by a correction gate conditioned on the outcome of the
measurement is equivalent to a destructive measurement and a reset. But it is not fault-equivalent
since a single measurement fault in the non-destructive scenario is equivalent to two independent
faults in the destructive scenario.
\begin{equation}
   \includegraphics[width=.57\textwidth]{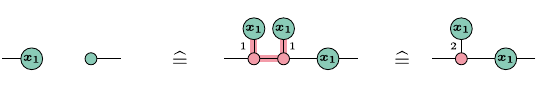}
\end{equation}
In contrast, repeating two non-destructive measurements followed by a classically controlled
correction is fault-equivalent to a destructive measurement and a reset. Here the two measurements
form a small classical repetition code, creating a detector that catches single measurement errors.
Now it requires at least two individual faults to cause an error that is equivalent to a weight two
auxiliary error in the destructive setting.
\begin{equation}
   \includegraphics[width=.57\textwidth]{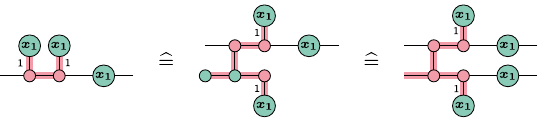}
\end{equation}
Instead of in time, the two repeated non-destructive measurements can fault-equivalently be
distributed in space on two auxiliary qubits. This reduces the overall cycle time as the
measurements can be executed in parallel.

\section{Additional Results}
\label{sec:app_stab_res}

\begin{figure}[t]
    \centering
    \includegraphics[width=.85\textwidth]{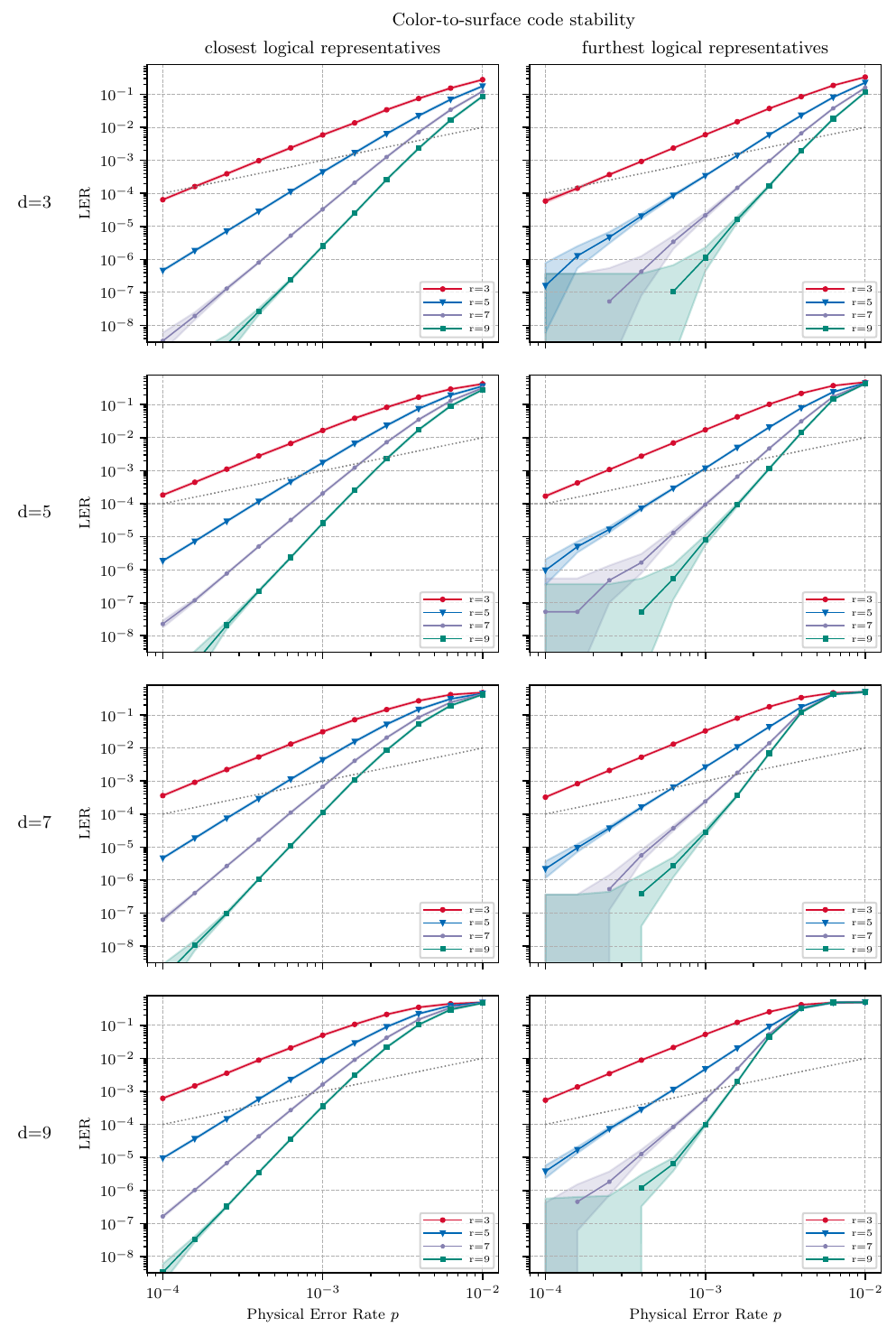}
    \caption{Logical error rates for stability experiments from color code to surface code.
    Experiments were conducted in \texttt{Stim}~\cite{gidney2021} under the SI1000 noise model for
    distances $d\in\{3,5,7,9\}$ and $r\in\{3,5,7,9\}$.  }
    \label{fig:c2s_stab_results_all}
\end{figure}

Fig.~\ref{fig:c2s_stab_results_all} shows the results for $d\in{3,5,7,9}$ color-to-surface code
stability with $r\in\{3,5,7,9\}$ for both the closest and furthest logical representatives (For
stability layouts see Fig.~\ref{fig:stab_layouts}).

\section{Additional Figures}
\label{sec:add_fig}

\begin{figure}[t]
    \centering
    \includegraphics[width=\textwidth]{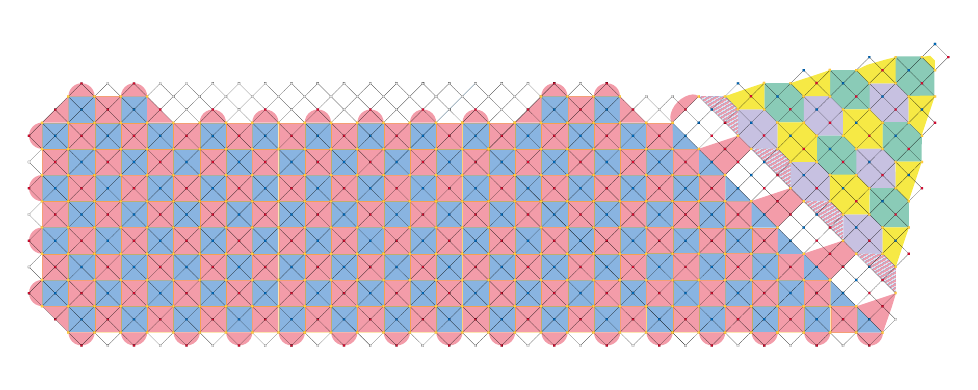}
    \caption{Stability experiment layout of a joint XX measurement between a color code and a yoked
    surface code. The layout considers the closest logical representative of the yoked surface code
    and the furthest logical representative of the color code. This illustrates a typical scenario in
    which previous lattice surgery steps have fixed the logical representative on the opposite side of
    the patch for the color code. In this case, determining the branch of the joint logical measurement
    requires multiplying the relevant stabilizer measurement outcomes across the entire patch. On the
    color code's side, only the green and yellow stabilizers contribute to the preserved stabilizer
    product.}
    \label{fig:c2y_far_stab}
\end{figure}

Fig.~\ref{fig:c2y_far_stab} shows the color-to-yoked-surface code for the closest logical
representative of the yoked surface code and the furthest logical representative of the color code.

\FloatBarrier

\bibliographystyle{naturemag}
\bibliography{main}

\end{document}